\documentclass[final,5p,times,twocolumn,number]{elsarticle}

\usepackage[T1]{fontenc}
\usepackage[utf8]{inputenc}
\usepackage{textcomp}
\usepackage{amsmath,amssymb}
\usepackage{newtxtext,newtxmath}
\usepackage{microtype}

\usepackage{graphicx}
\usepackage[table,dvipsnames]{xcolor}
\usepackage{booktabs}
\usepackage{array}
\usepackage{threeparttable}
\usepackage{multirow}
\usepackage{longtable}
\usepackage{tabularx}
\usepackage{rotating}
\usepackage{pdflscape}
\usepackage{makecell}
\usepackage{enumitem}
\renewcommand{\arraystretch}{1.15}

\usepackage{tikz}
\usetikzlibrary{positioning,fit,arrows.meta,shapes.misc,shapes.geometric,%
                calc,backgrounds,matrix,decorations.pathreplacing,decorations.pathmorphing,patterns}

\usepackage{hyperref}
\hypersetup{
  colorlinks = true,
  citecolor  = magenta,
  linkcolor  = magenta,
  urlcolor   = magenta,
  filecolor  = magenta,
  breaklinks = true,
  pdftitle   = {Sustainable and resilient AI data centers},
  pdfauthor  = {Md Fazley Rafy, Muhammad Imran Hossain, Md. Salehin Seyam, Whashak Faeid, Syed Mithun Ali},
  pdfkeywords= {hyperscale data center, artificial intelligence, liquid cooling,
                grid integration, water use effectiveness, cyber-physical security}
}
\usepackage{xurl}
\biboptions{sort&compress}

\newcommand{\safeincludegraphics}[2][]{%
  \IfFileExists{#2}{\includegraphics[#1]{#2}}{%
    \IfFileExists{#2.png}{\includegraphics[#1]{#2.png}}{%
      \IfFileExists{#2.pdf}{\includegraphics[#1]{#2.pdf}}{%
        \fbox{\parbox{0.86\linewidth}{\centering\vspace{1em}
        \textbf{Artwork file not found}\\[0.3em]
        \texttt{\detokenize{#2}}\vspace{1em}}}%
      }%
    }%
  }%
}

\definecolor{phbg}{RGB}{247,247,250}
\definecolor{phline}{RGB}{150,150,160}

\newcommand{\figref}[1]{Fig.~\ref{#1}}
\newcommand{\tabref}[1]{Table~\ref{#1}}
\newcommand{\eqnref}[1]{Eq.~(\ref{#1})}
\newcommand{\secref}[1]{Section~\ref{#1}}

\newcommand{\COe}{CO\textsubscript{2}e}

\newcolumntype{L}[1]{>{\raggedright\arraybackslash}p{#1}}
\newcolumntype{C}[1]{>{\centering\arraybackslash}p{#1}}

\newlength{\swwidth}
\AtBeginDocument{\setlength{\swwidth}{\textheight}}

\definecolor{hdrgray}{RGB}{235,235,240}
\newcommand{\hdr}[1]{\textbf{#1}}

\usepackage[nointegrals]{wasysym}

\definecolor{dcOps}   {RGB}{ 52, 84,138}   
\definecolor{dcGrid}  {RGB}{ 46,120, 86}   
\definecolor{dcEnv}   {RGB}{ 26,112,130}   
\definecolor{dcSec}   {RGB}{163, 78, 70}   
\definecolor{dcWarm}  {RGB}{178,128, 52}   
\definecolor{dcInk}   {RGB}{ 38, 43, 54}   
\definecolor{dcRule}  {RGB}{146,154,168}   
\definecolor{dcWash}  {RGB}{243,244,246}   
\definecolor{dcPaper} {RGB}{255,255,255}

\definecolor{dcEraA}  {RGB}{104,114,134}   
\definecolor{dcEraB}  {RGB}{ 74,102,146}   
\definecolor{dcEraC}  {RGB}{ 46,110,120}   
\definecolor{dcEraD}  {RGB}{166,116, 58}   

\tikzset{
  dcfig/.style={
    font=\small,
    line width=0.6pt,
    every node/.append style={align=center},
    >={Stealth[length=2.2mm,width=1.6mm]},
  },
  dcpanel/.style 2 args={
    draw=#1, line width=0.7pt, rounded corners=1.6pt,
    fill=#1!5, text=dcInk, inner sep=5pt, align=left,
    text width=#2, font=\scriptsize,
  },
  dcbox/.style={
    draw=dcRule, line width=0.6pt, rounded corners=1.6pt,
    fill=dcPaper, text=dcInk, inner sep=5pt,
    font=\scriptsize, align=center,
  },
  dcbox fill/.style={dcbox, fill=dcWash},
  dcstage/.style={
    dcbox, minimum height=9mm, align=center,
  },
  dchead/.style={
    font=\bfseries\scriptsize, text=dcPaper,
    inner xsep=5pt, inner ysep=3pt, align=left,
  },
  dcflow/.style={->, line width=0.9pt, draw=dcInk},
  dcweak/.style={->, line width=0.6pt, draw=dcRule},
  dcback/.style={->, line width=0.6pt, draw=dcWarm, densely dashed},
  dcpair/.style={<->, line width=0.6pt, draw=dcRule, densely dotted},
  dclab/.style={font=\scriptsize, text=dcInk, align=center},
  dcnote/.style={font=\scriptsize, text=dcRule, align=left},
}

\newcommand{\dcs}{\fontsize{6.6}{7.8}\selectfont}
\newcommand{\dcsub}[1]{{\dcs\textcolor{dcRule}{#1}}}

\begin{document}

\begin{frontmatter}

\title{Sustainable and Resilient Hyperscale AI Data Centers: A Systematic Review and Integrated Multi-Domain Framework}

\author[aff5]{Md Fazley Rafy}
\author[aff1]{Muhammad Imran Hossain}
\author[aff2]{Md.\ Salehin Seyam}
\author[aff4]{Whashak Faeid}
\author[aff2]{Syed Mithun Ali\corref{cor1}}
\ead{mithun@ipe.buet.ac.bd}
\cortext[cor1]{Corresponding author.}

\affiliation[aff5]{organization={Department of Computer Science,
            West Virginia University},
            city={Morgantown},
            postcode={26506},
            state={WV},
            country={USA}}

\affiliation[aff1]{organization={Lane Department of Computer Science and
            Electrical Engineering, West Virginia University},
            city={Morgantown},
            postcode={26506},
            state={WV},
            country={USA}}

\affiliation[aff2]{organization={Department of Industrial and Production
            Engineering, Bangladesh University of Engineering and Technology},
            city={Dhaka},
            postcode={1000},
            country={Bangladesh}}

\affiliation[aff4]{organization={Department of Industrial and Systems
            Engineering, North Carolina State University},
            city={Raleigh},
            postcode={27695},
            state={NC},
            country={USA}}

\begin{abstract}
The rapid expansion of hyperscale artificial intelligence (AI) data centers is creating coupled challenges across facility operation, electric-grid interaction, environmental sustainability, and cyber-physical security. These challenges are often studied independently even though the underlying infrastructure is shared and an intervention in one domain can alter conditions in another. This paper presents a systematic review of this coupled problem using a documented search and screening protocol. A total of 1,509 records published between January 2015 and June 2026 were screened, from which 155 sources spanning peer-reviewed literature, national laboratory and agency reports, standards, and regulatory instruments were retained and appraised. The evidence is organized into four domains: operational infrastructure, grid and energy interaction, environmental sustainability, and cyber-physical security. Across these domains, the review identifies recurring constraints associated with high rack power density and cooling, reliability and infrastructure scaling, fast and concentrated electrical demand, interconnection and renewable-energy mismatch, water and lifecycle carbon impacts, hardware turnover, and the convergence of information technology and operational technology. The synthesis shows that these constraints are interdependent; actions that improve cooling, workload utilization, grid flexibility, environmental performance, or centralized control can create secondary effects outside their initiating domain. To address this coordination problem, an Integrated Multi-Domain Data Center framework (IMD-DC) is proposed. IMD-DC combines multi-domain monitoring, domain-specific candidate interventions, cross-domain admissibility screening, external policy and operational constraints, and post-action performance verification within a closed-loop supervisory structure. The framework is intended to support facility-level decisions without assuming that improvement in one domain produces a system-level benefit. The review further examines future developments that may reshape these interactions, including advances in accelerator and semiconductor efficiency, lower-cost computing, large-scale renewable-energy deployment, energy-storage technologies, cooling systems, grid-interactive operation, and emerging infrastructure and security technologies. These developments are assessed in terms of how they may relieve, shift, or introduce constraints across the four domains. The resulting synthesis provides both a present-day assessment of hyperscale AI data-center challenges and a structured basis for evaluating how future technology and infrastructure changes may alter their sustainable and resilient operation.
\end{abstract}

\begin{keyword}
Hyperscale data center \sep
Artificial intelligence infrastructure \sep
Liquid cooling \sep
Grid integration and demand flexibility \sep
Water use effectiveness \sep
Cyber-physical security \sep
Sustainability assessment \sep Energy Efficiency \sep Demand response \sep Life cycle assessment \sep Operational technology security	
\end{keyword}

\end{frontmatter}

\begin{table*}[!t]
\section*{Nomenclature}
\addcontentsline{toc}{section}{Nomenclature}
\label{sec:nomenclature}
\centering
\footnotesize
\setlength{\tabcolsep}{3pt}
\begin{tabular}{@{}L{0.070\linewidth}L{0.243\linewidth}
                    L{0.070\linewidth}L{0.243\linewidth}
                    L{0.070\linewidth}L{0.243\linewidth}@{}}
\toprule
\hdr{Symbol} & \hdr{Meaning} &
\hdr{Symbol} & \hdr{Meaning} &
\hdr{Symbol} & \hdr{Meaning} \\
\midrule

BESS   & Battery energy storage system
& BMS    & Building management system
& CDU    & Coolant distribution unit \\

CUE    & Carbon usage effectiveness
& DCIM   & Data center infrastructure management
& DRSI   & Data-Center Resilience and Sustainability Index \\

ERF    & Energy reuse factor
& ETTR   & Effective training time ratio
& FTE    & Full-time equivalent \\

ICS    & Industrial control system
& IMD-DC & Integrated Multi-Domain Data Center framework
& MTBF   & Mean time between failures \\

MTTR   & Mean time to repair
& OT     & Operational technology
& PCC    & Point of common coupling \\

PDU    & Power distribution unit
& PRISMA & Preferred Reporting Items for Systematic Reviews and Meta-Analyses
& PUE    & Power usage effectiveness \\

RoCoF  & Rate of change of frequency
& SCADA  & Supervisory control and data acquisition
& SIEM   & Security information and event management \\

SLA    & Service-level agreement
& SOC    & Security operations center
& SoC    & State of charge \\

THD    & Total harmonic distortion
& TRL    & Technology readiness level
& UPS    & Uninterruptible power supply \\

WUE    & Water usage effectiveness
&        &
&        & \\

\bottomrule
\end{tabular}
\end{table*}
\section{Introduction}
\label{sec:introduction}

\begin{figure*}
    \centering
    \includegraphics[width=1\linewidth]{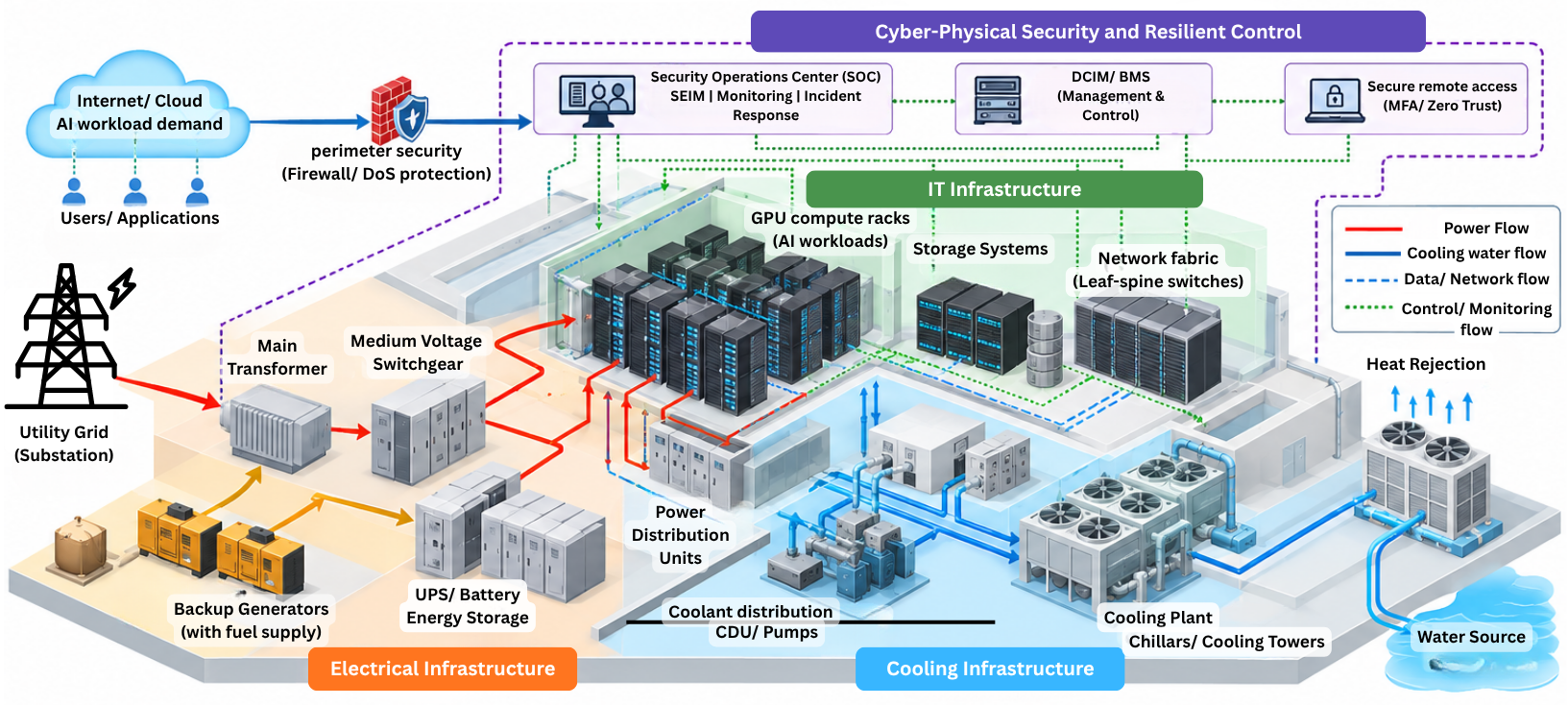}
    \caption{Major components and external interfaces of Hyper-scale AI data center}
    \label{fig:overall}
\end{figure*}
Data centers evolved from centralized mainframe rooms into enterprise server facilities and, later, into hyperscale campuses designed around large numbers of standardized computing and networking resources. During this evolution, improvements in server utilization, cooling, power distribution, and facility design allowed computing capacity to grow substantially without a proportional increase in energy use during much of the 2010s \cite{koomey2011growth,masanet2020recalibrating, barroso2018datacenter}. The recent expansion of artificial intelligence (AI) has changed this trajectory. Modern AI infrastructure increasingly relies on dense clusters of GPUs and other accelerators whose electrical and thermal requirements differ substantially from conventional enterprise computing. Rack power has moved well beyond traditional server-room densities, long-running distributed training jobs depend on large numbers of tightly coupled devices, and liquid-assisted cooling is increasingly required to remove the resulting heat \cite{nvidia_dgx_superpod_h100,alkez2025cooling, kokolis2025reliability}. These changes extend the data-center problem beyond computing performance alone. As illustrated in Fig.~\ref{fig:overall}, a hyperscale AI data center combines external network access, utility-grid connection, transformers and switchgear, UPS and battery systems, high-density compute and storage, network fabrics, liquid-cooling equipment, water and heat-rejection systems, and cyber-physical monitoring and control. These subsystems are physically and operationally connected. A cooling decision changes electricity and water use; workload scheduling changes both computing performance and the power profile observed at the point of common coupling; hardware replacement changes operational efficiency and lifecycle emissions; and centralized monitoring increases control capability while also increasing the consequence of a compromised management path \cite{TAKCI20253661,shehabi2024lbnl,ghgprotocol2011, li2023critical}. Hyperscale AI facilities must therefore be considered as coupled cyber-physical infrastructure rather than as independent compute, power, cooling, and security systems. Existing studies provide substantial evidence within individual areas such as thermal management, power-system interaction, water and carbon accounting, reliability, and industrial-control security \cite{alkez2025cooling,chen2025electricity,TAKCI20253661, shehabi2024lbnl,li2023critical}. However, decisions made within one area can shift cost or risk to another, while the relevant evidence is spread across research communities that use different metrics, assumptions, and system boundaries. A systematic synthesis is therefore needed to identify the main constraints, establish their cross-domain relationships, and define how available interventions can be evaluated without assuming that improvement in one domain improves the complete facility.

The main contributions of this paper are:
\begin{itemize}[leftmargin=*]
    \item A PRISMA-based systematic synthesis of 155 retained sources
    covering four domains of hyperscale AI data centers: operations,
    grid and energy interaction, environmental sustainability, and
    cyber-physical security.

    \item A common representation of the hyperscale AI data-center plant
    and its principal performance indicators, providing a consistent
    physical basis for relating challenges across electrical, thermal,
    computing, environmental, and control infrastructure.

    \item A consolidated assessment of the recurring challenges within
    the four domains and the mechanisms through which actions in one
    domain can create secondary effects in another.

    \item The Integrated Multi-Domain Data Center framework (IMD-DC), a
    supervisory structure that combines multi-domain monitoring,
    candidate interventions, cross-domain admissibility screening,
    external operating requirements, and post-action verification.

    \item A forward-looking assessment of emerging developments in
    accelerators, interconnects, cooling, renewable energy, storage,
    grid-interactive operation, automation, and cyber-physical security
    and how these developments may alter existing constraints or create
    new cross-domain interactions.
\end{itemize}
The remainder of the paper is organized as follows. Section~2 describes the systematic review methodology and evidence-selection process. Section~3 presents the major data-center components, their interactions, and the indicators used to evaluate their operation. Section~4 synthesizes the operational, grid and energy, environmental, and cyber-physical security challenges identified in the literature. Section~5 presents the proposed IMD-DC framework and its coordination logic. Section~6 discusses future technologies and infrastructure developments that may change the operation, sustainability, and resilience of hyperscale AI data centers, followed by the Conclusion.
\newcommand{\nIdentified}{1842}   
\newcommand{\nGrey}{164}          
\newcommand{\nDuplicates}{497}    
\newcommand{\nScreened}{1509}     
\newcommand{\nExcludedTA}{1162}   
\newcommand{\nFullTextDB}{347}    
\newcommand{\nCitation}{41}       
\newcommand{\nFullText}{388}      
\newcommand{\nExcludedFT}{233}    
\newcommand{\nIncluded}{155}      
\newcommand{\nCitationInc}{26}    
\newcommand{\nExFTcloud}{147}    
\newcommand{\nExFTsuper}{31}     
\newcommand{\nExFTunavail}{11}   
\newcommand{\nExFTopinion}{44}   
\newcommand{\kappaTA}{0.81}       
\newcommand{\kappaFT}{0.86}       
\newcommand{\lastSearch}{12 June 2026}  
\newcommand{\nScopus}{612}
\newcommand{\nWos}{431}
\newcommand{\nIeee}{456}
\newcommand{\nScidir}{218}
\newcommand{\nAcm}{125}
\newcommand{\nTotalRaw}{2006}   
\newcommand{\kappaQual}{0.74}   
\newcommand{\kappaBurden}{0.71} 

\section{Review Methodology}\label{sec:methodology}
The review follows the PRISMA 2020 reporting structure \cite{page2021prisma}, adapted for an engineering literature in which peer-reviewed studies, standards, regulatory instruments, national laboratory reports, and technical specifications provide complementary forms of evidence. The target population is the hyperscale AI data center: a facility dominated by accelerator-based computing and the electrical, thermal, networking, control, environmental, and security infrastructure required to operate it. Rack densities above approximately 30~kW/rack \cite{alkez2025cooling} and campus loads of 50~MW or more were used as practical screening guides rather than universal definitions; the 50~MW value is a review-specific threshold because utility and regulatory definitions vary by jurisdiction and connection voltage. Evidence from smaller facilities or adjacent cyber-physical systems was retained only when the reported physical process, device class, electrical topology, or control mechanism transferred directly to the target population. General cloud-computing and software-security studies without a facility-level electrical, thermal, environmental, or cyber-physical consequence were excluded. The review addresses four questions: (RQ1) what operational, grid and energy, environmental, and cyber-physical security challenges are reported for hyperscale AI data centers; (RQ2) how these challenges interact across domains and where an intervention in one domain can create a secondary burden in another; (RQ3) what measurements and technical interventions can support coordinated multi-domain management; and (RQ4) which emerging technologies and infrastructure developments could materially change these challenges or their interactions.

Scopus, Web of Science Core Collection, IEEE Xplore, ScienceDirect, and the ACM Digital Library were searched for literature published between January 2015 and \lastSearch{}. Institutional and standards sources were also searched because engineering quantities relevant to data-center infrastructure are frequently reported outside archival journals. These sources included Lawrence Berkeley National Laboratory, the International Energy Agency, Uptime Institute, ASHRAE TC~9.9, NIST, IEC/ISO, the European Commission, and relevant equipment-vendor documentation. Engineering Village was evaluated during search design but was not added because a pilot search found 94\% overlap among its first 200 results with records already retrieved from Scopus and IEEE Xplore. The search combined three concept blocks. Terms within each block were combined with \texttt{OR}, while the three blocks were combined with \texttt{AND}. The domain block was executed separately for each of the four review domains, as summarized in Table~\ref{tab:search_blocks}.
\begin{table}[t]
\centering
\caption{Concept blocks used in the literature search.}
\label{tab:search_blocks}
\footnotesize
\setlength{\tabcolsep}{3pt}
\renewcommand{\arraystretch}{1.08}
\begin{tabularx}{\columnwidth}{L{0.23\columnwidth}X}
\toprule
\hdr{Search block} & \hdr{Representative terms} \\
\midrule

Facility &
data center; hyperscale; colocation; server farm \\

AI workload &
AI; GPU; accelerator; machine learning; deep learning;
large language model \\

Operations &
liquid cooling; immersion cooling; power density;
reliability; checkpointing; maintainability \\

Grid and energy &
grid integration; demand response; frequency regulation;
power quality; interconnection; transmission; microgrid \\

Environment &
water use; carbon footprint; lifecycle assessment;
embodied carbon; e-waste; heat reuse \\

Cyber-physical security &
operational technology; SCADA; building management system;
BACnet; Modbus; firmware integrity; zero trust;
intrusion detection \\

\bottomrule
\end{tabularx}
\end{table}
The domain block was expanded with technical terms including liquid cooling, immersion cooling, reliability, checkpointing, demand response, frequency regulation, power quality, interconnection, transmission, water use, carbon footprint, lifecycle assessment, operational technology, building management systems, SCADA, firmware integrity, zero trust, and intrusion detection. The domain block was executed separately for the four review domains so that the corresponding literatures could be screened independently before synthesis. Pre-2015 sources were admitted only through backward or forward citation chasing when they supplied a definition, standard, or established mechanism needed to interpret later work. Records were deduplicated in Zotero by DOI and then by normalized title and first author, and screening was conducted in Rayyan with reviewer decisions hidden until each stage was complete.

Table~\ref{tab:review_criteria} summarizes the eligibility and evidence-use rules applied at title/abstract screening and full-text assessment. Grey literature was retained when it supplied engineering quantities, standards, regulatory requirements, sector-scale measurements, or infrastructure specifications unavailable in peer-reviewed sources. Vendor documentation was restricted to directly verifiable physical specifications, such as rack power, thermal design power, dimensions, and connection requirements; vendor claims of comparative performance, commercial superiority, or environmental benefit were not used as independent evidence.

\begin{table*}[t]
\centering
\caption{Eligibility and evidence-use criteria for the systematic review.}
\label{tab:review_criteria}
\small
\setlength{\tabcolsep}{4pt}
\renewcommand{\arraystretch}{1.05}
\begin{tabularx}{\textwidth}{L{0.17\textwidth}X X}
\toprule
\hdr{Category} & \hdr{Included} & \hdr{Excluded or restricted use} \\
\midrule

Population and topic &
Hyperscale AI data-center operations, grid interaction, environmental
sustainability, or cyber-physical security; evidence from smaller or
adjacent systems where the mechanism or device class transfers directly &
General cloud, enterprise IT, or machine-learning studies without a
transferable facility-level consequence \\

Evidence type &
Measurements, validated models, systematic reviews, national-laboratory
or agency reports, standards, regulatory instruments, and technical
specifications &
Opinion articles, unsupported promotional material, conference abstracts,
and claims without a stated method or evidence basis \\

Publication period &
January 2015--\lastSearch{}, with older definitional or foundational
sources admitted through citation chasing &
Superseded versions when a later authoritative version was available \\

Availability &
Full-text English-language sources &
Unavailable full text or results reported only through a secondary
summary \\

Vendor evidence &
Device-level physical specifications and documented operating limits &
Comparative performance, sustainability, or commercial claims made by a
vendor about its own product \\

\bottomrule
\end{tabularx}
\end{table*}

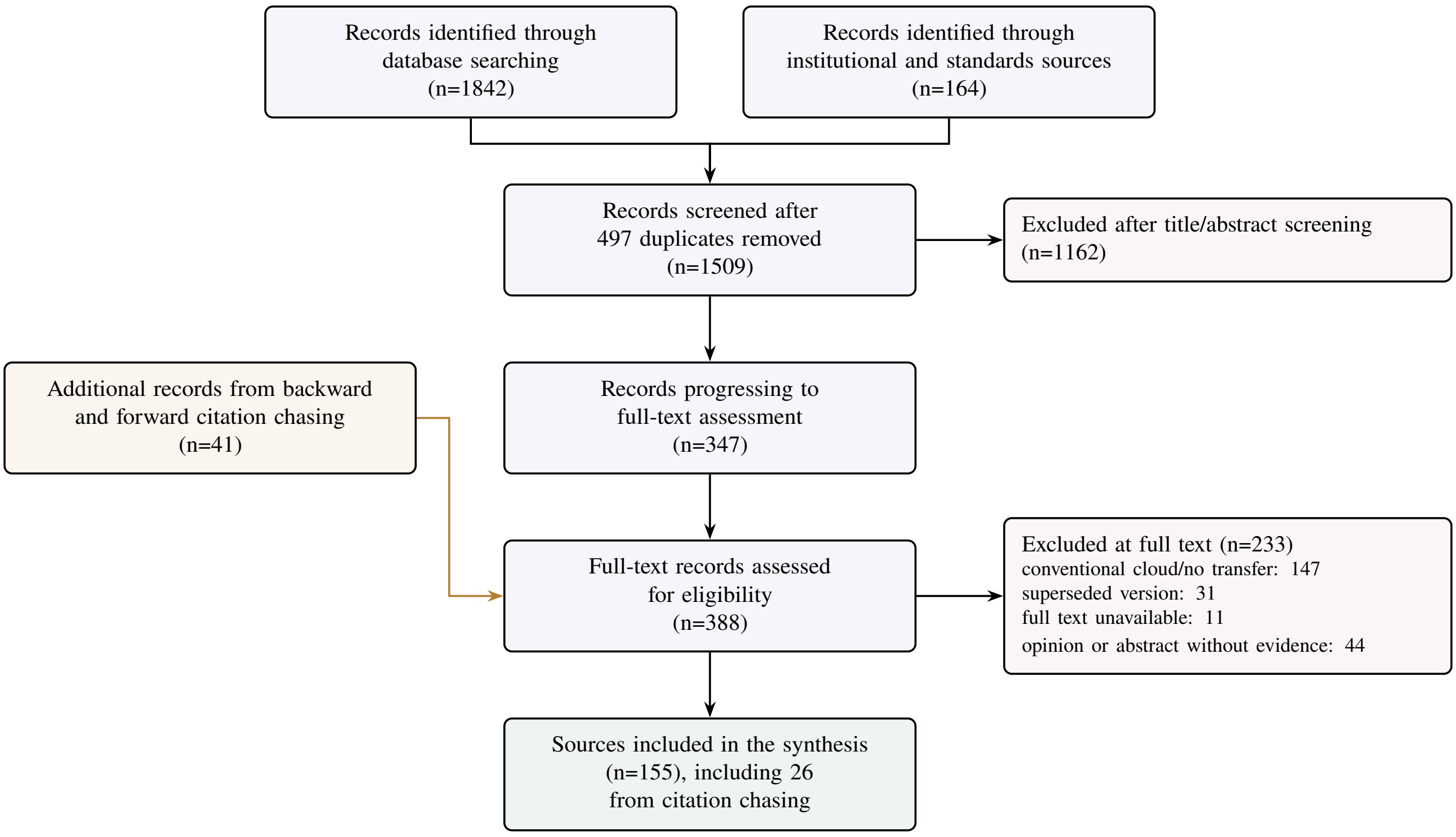
\begin{figure*}[!t]
\centering
\resizebox{0.88\linewidth}{!}{%
\begin{tikzpicture}[
  font=\small,
  box/.style={draw,thick,rounded corners=3pt,align=center,inner sep=7pt,
              text width=5.2cm,minimum height=1.05cm,fill=dcOps!5},
  exbox/.style={draw,thick,rounded corners=3pt,align=left,inner sep=7pt,
              text width=5.7cm,minimum height=1.05cm,fill=dcSec!5},
  chbox/.style={draw,thick,rounded corners=3pt,align=center,inner sep=7pt,
              text width=5.2cm,minimum height=1.05cm,fill=dcWarm!8},
  ar/.style={-{Stealth[length=2.2mm,width=1.6mm]},thick}
]

\node[box] (id) {Records identified through\\database searching\\
(n=\nIdentified)};
\node[box,right=0.9cm of id] (grey)
{Records identified through\\institutional and standards sources\\
(n=\nGrey)};

\node[box,below=0.9cm of $(id.south)!0.5!(grey.south)$,anchor=north] (scr)
{Records screened after\\\nDuplicates{} duplicates removed\\
(n=\nScreened)};

\node[box,below=0.9cm of scr] (prog)
{Records progressing to\\full-text assessment\\
(n=\nFullTextDB)};

\node[box,below=0.9cm of prog] (full)
{Full-text records assessed\\for eligibility\\
(n=\nFullText)};

\node[box,below=0.9cm of full,fill=dcGrid!8] (inc)
{Sources included in the synthesis\\
(n=\nIncluded), including \nCitationInc{}\\from citation chasing};

\node[exbox,right=1.2cm of scr] (ex1)
{Excluded after title/abstract screening\\
(n=\nExcludedTA)};

\node[exbox,right=1.2cm of full] (ex2)
{Excluded at full text (n=\nExcludedFT)\\
\footnotesize
conventional cloud/no transfer: \nExFTcloud\\
superseded version: \nExFTsuper\\
full text unavailable: \nExFTunavail\\
opinion or abstract without evidence: \nExFTopinion};

\node[chbox,left=1.2cm of prog] (chase)
{Additional records from backward\\and forward citation chasing\\
(n=\nCitation)};

\draw[ar] (id.south) -- ++(0,-0.35) -| (scr.north);
\draw[ar] (grey.south) -- ++(0,-0.35) -| (scr.north);
\draw[ar] (scr) -- (prog);
\draw[ar] (prog) -- (full);
\draw[ar] (full) -- (inc);
\draw[ar] (scr) -- (ex1);
\draw[ar] (full) -- (ex2);
\draw[ar,draw=dcWarm] (chase.east) -- ++(0.45,0) |- (full.west);

\end{tikzpicture}}
\caption{Source-selection process reported using the PRISMA 2020
structure \cite{page2021prisma}. Institutional and standards sources are
included because relevant engineering quantities and compliance
requirements are frequently published outside peer-reviewed journals.}
\label{fig:prisma}
\end{figure*}

Figure~\ref{fig:prisma} reports the source-selection process. Two reviewers screened records independently at both title/abstract and full-text stages. Agreement was $\kappa=\kappaTA{}$ and $\kappa=\kappaFT{}$, respectively; disagreements were resolved by discussion and, where required, by a third reviewer. Backward and forward citation chasing was recorded as a separate identification stream because those records were not obtained from the keyword search.

Source type and methodological quality were evaluated separately. Peer-reviewed journal and conference studies were eligible for technical claims subject to methodological quality. National-laboratory, agency, and industry-body reports were used for sector-scale quantities when the analytical method and reporting boundary were stated. Standards and regulatory instruments were used for definitions, thresholds, and obligations rather than as evidence of field performance. Vendor documentation was limited to physical specifications. Preprints were retained when their methods were sufficiently documented, but no major conclusion was based on a preprint alone. Methodological quality was judged from data provenance, validation against measurement where applicable, uncertainty reporting, reproducibility of the method, and whether the stated conclusions remained within the evidence provided. A source with undocumented data provenance, an unvalidated performance model, a vendor self-evaluation used as a performance claim, or conclusions unsupported by the reported method was treated as low-confidence evidence. 

For each retained source, the reviewers recorded publication year, source type, study design, geographic scope where applicable, relevant domain or domains, reported challenge, quantitative indicator where available, intervention or management mechanism, cross-domain implication, and transferability to hyperscale AI facilities. Because the evidence base combines field measurements, simulations, engineering studies, reviews, standards, and regulatory documents with non-comparable outcome measures, statistical meta-analysis was not appropriate. A structured narrative synthesis was therefore used. Evidence was first coded into the operational, grid and energy, environmental, and cyber-physical security domains and then grouped by recurring physical or organizational challenge. Cross-domain relationships were recorded when a mechanism reported in one domain altered a measured or constrained quantity in another. Future-facing evidence was coded separately when it described a technology or infrastructure development capable of changing these relationships. This procedure produced the evidence base used for the four-domain challenge synthesis, the proposed multi-domain framework, and the assessment of future technology and infrastructure developments.

\section{Reference architecture and performance indicators}
\label{sec:architecture}

The four domains reviewed in this paper are studied by communities that do not share a vocabulary. A power systems engineer and a cluster scheduling researcher can both use the word load and mean incompatible things. This section sets out the plant, component by component, so that later claims about burden moving between domains refer to identifiable equipment. It then gives the indicator each component is actually managed against, so that later claims about improvement refer to a measured quantity.

\subsection{The plant and how its components connect}
\label{subsec:arch_plant}

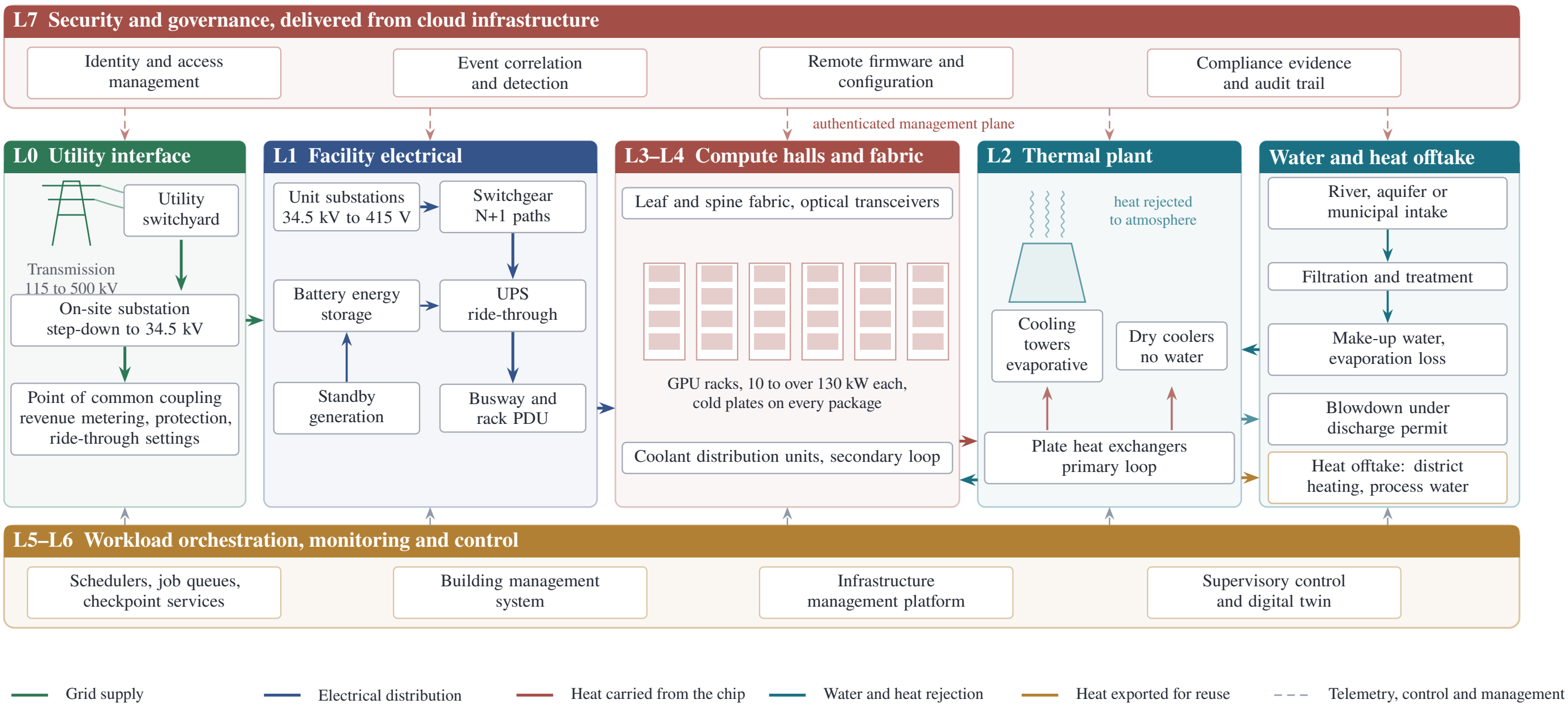
\begin{figure*}[!htbp]
\centering
\resizebox{\linewidth}{!}{%
\begin{tikzpicture}[
  zlab/.style={font=\fontsize{8.2}{9.4}\selectfont\bfseries, text=white,
        inner sep=0pt, anchor=west},
  unit/.style={draw=dcRule!85, line width=0.5pt, fill=white,
        rounded corners=1.6pt, inner sep=3pt, align=center,
        font=\fontsize{6.8}{7.9}\selectfont, text=dcInk},
  tag/.style={font=\fontsize{6.4}{7.4}\selectfont, text=dcInk, align=center},
  flow/.style={-{Stealth[length=2.2mm,width=1.6mm]}, line width=1.1pt},
  thinflow/.style={-{Stealth[length=1.9mm,width=1.4mm]}, line width=0.8pt},
  ctrl/.style={-{Stealth[length=1.7mm,width=1.3mm]}, line width=0.55pt,
        draw=dcRule, densely dashed},
  seclink/.style={-{Stealth[length=1.7mm,width=1.3mm]}, line width=0.55pt,
        draw=dcSec!70, densely dashed},
  flab/.style={font=\fontsize{6.0}{7.0}\selectfont, inner sep=1.2pt,
        fill=white, align=center}]

\def\zt{7.15}
\def\zb{2.15}

\foreach \x/\w/\c/\n in {%
  0/3.30/dcGrid/{L0\ \ Utility interface},
  3.55/4.55/dcOps/{L1\ \ Facility electrical},
  8.35/4.70/dcSec/{L3--L4\ \ Compute halls and fabric},
  13.30/3.60/dcEnv/{L2\ \ Thermal plant},
  17.15/3.55/dcEnv/{Water and heat offtake}}{
  \draw[draw=\c!35, line width=0.6pt, fill=\c!5, rounded corners=3pt]
       (\x,\zb) rectangle ({\x+\w},\zt);
  \fill[\c, rounded corners=2.5pt] (\x,{\zt-0.44}) rectangle ({\x+\w},\zt);
  \fill[\c] (\x,{\zt-0.44}) rectangle ({\x+\w},{\zt-0.30});
  \node[zlab] at ({\x+0.12},{\zt-0.22}) {\n};}

\begin{scope}[shift={(0.92,5.72)}, draw=dcGrid, line width=0.6pt]
  \draw (-0.26,0) -- (-0.11,0.88) -- (0.11,0.88) -- (0.26,0);
  \draw (-0.19,0.42) -- (0.19,0.42);
  \draw (-0.32,0.63) -- (0.32,0.63);
  \draw (-0.40,0.82) -- (0.40,0.82);
  \draw[dcGrid!55] (0.32,0.63) .. controls (0.85,0.46) .. (1.30,0.63);
  \draw[dcGrid!55] (0.40,0.82) .. controls (0.93,0.65) .. (1.30,0.82);
\end{scope}
\node[tag, anchor=north, text=dcInk!75] at (0.92,5.60)
     {Transmission\\115 to 500~kV};
\node[unit, text width=1.35cm] (sy) at (2.42,6.20) {Utility\\switchyard};
\node[unit, text width=2.90cm] (sub) at (1.65,4.70)
     {On-site substation\\step-down to 34.5~kV};
\node[unit, text width=2.90cm] (pcc) at (1.65,3.35)
     {Point of common coupling\\revenue metering, protection,\\ride-through settings};
\draw[flow, draw=dcGrid] (2.42,5.80) -- (2.42,5.10);
\draw[flow, draw=dcGrid] (sub) -- (pcc);

\node[unit, text width=1.78cm] (tx)  at (4.68,6.25) {Unit substations\\34.5~kV to 415~V};
\node[unit, text width=1.78cm] (swg) at (6.95,6.25) {Switchgear\\N+1 paths};
\node[unit, text width=1.78cm] (bat) at (4.68,4.90) {Battery energy\\storage};
\node[unit, text width=1.78cm] (ups) at (6.95,4.90) {UPS\\ride-through};
\node[unit, text width=1.78cm] (gen) at (4.68,3.50) {Standby\\generation};
\node[unit, text width=1.78cm] (pdu) at (6.95,3.50) {Busway and\\rack PDU};
\draw[flow, draw=dcOps] (tx) -- (swg);
\draw[flow, draw=dcOps] (swg) -- (ups);
\draw[flow, draw=dcOps] (ups) -- (pdu);
\draw[thinflow, draw=dcOps] (bat) -- (ups);
\draw[thinflow, draw=dcOps] (gen) -- (bat);

\node[unit, text width=4.30cm] (fab) at (10.70,6.30)
     {Leaf and spine fabric, optical transceivers};
\begin{scope}[shift={(8.74,4.16)}]
  \foreach \i in {0,...,5}{
    \draw[draw=dcSec!55, line width=0.5pt, fill=white]
         ({\i*0.72},0) rectangle ({\i*0.72+0.56},1.32);
    \foreach \j in {0,...,3}{
      \fill[dcSec!28] ({\i*0.72+0.07},{0.14+\j*0.31})
           rectangle ({\i*0.72+0.49},{0.36+\j*0.31});}}
\end{scope}
\node[tag, anchor=north] at (10.70,4.04)
     {GPU racks, 10 to over 130~kW each,\\cold plates on every package};
\node[unit, text width=4.30cm] (cdu) at (10.70,2.82)
     {Coolant distribution units, secondary loop};

\begin{scope}[shift={(14.25,4.95)}]
  \draw[draw=dcEnv!70, line width=0.6pt, fill=dcEnv!10]
       (-0.52,0) -- (-0.33,0.80) -- (0.33,0.80) -- (0.52,0) -- cycle;
  \foreach \d in {-0.21,0,0.21}{
    \draw[dcEnv!50, line width=0.5pt, decorate,
          decoration={snake, amplitude=0.55pt, segment length=3.5pt}]
         (\d,0.88) -- (\d,1.52);}
\end{scope}
\node[unit, text width=1.30cm] (twr) at (14.25,4.35)
     {Cooling\\towers\\evaporative};
\node[unit, text width=1.30cm] (dry) at (15.95,4.35)
     {Dry coolers\\no water};
\node[unit, text width=3.20cm] (phx) at (15.10,2.82)
     {Plate heat exchangers\\primary loop};
\draw[thinflow, draw=dcSec!80] (14.25,3.20) -- (14.25,3.80);
\draw[thinflow, draw=dcSec!80] (15.95,3.20) -- (15.95,3.80);
\node[tag, anchor=west, text=dcEnv!80, font=\fontsize{6.0}{7.0}\selectfont]
     at (14.98,6.18) {heat rejected\\to atmosphere};

\node[unit, text width=3.05cm] (intake) at (18.90,6.30)
     {River, aquifer or\\municipal intake};
\node[unit, text width=3.05cm] (treat) at (18.90,5.30)
     {Filtration and treatment};
\node[unit, text width=3.05cm] (makeup) at (18.90,4.30)
     {Make-up water,\\evaporation loss};
\node[unit, text width=3.05cm] (blow) at (18.90,3.35)
     {Blowdown under\\discharge permit};
\node[unit, text width=3.05cm, draw=dcWarm!55] (reuse) at (18.90,2.55)
     {Heat offtake: district heating, process water};
\draw[thinflow, draw=dcEnv] (intake) -- (treat);
\draw[thinflow, draw=dcEnv] (treat) -- (makeup);

\draw[flow, draw=dcGrid] (3.30,4.70) -- (3.55,4.70);
\draw[flow, draw=dcOps] (8.10,3.50) -- (8.35,3.50);
\draw[flow, draw=dcSec] (13.05,3.05) -- (13.30,3.05);
\draw[flow, draw=dcEnv] (13.30,2.52) -- (13.05,2.52);
\draw[flow, draw=dcEnv] (17.15,4.30) -- (16.90,4.30);
\draw[flow, draw=dcEnv!75] (16.90,3.35) -- (17.15,3.35);
\draw[flow, draw=dcWarm] (16.90,2.55) -- (17.15,2.55);

\draw[draw=dcSec!45, line width=0.7pt, fill=dcSec!5, rounded corners=4pt]
     (0,7.60) rectangle (20.70,9.00);
\fill[dcSec, rounded corners=2.5pt] (0,8.56) rectangle (20.70,9.00);
\fill[dcSec] (0,8.56) rectangle (20.70,8.86);
\node[zlab] at (0.12,8.78)
     {L7\ \ Security and governance, delivered from cloud infrastructure};
\foreach \x/\t in {%
  2.05/{Identity and access\\management},
  7.05/{Event correlation\\and detection},
  12.05/{Remote firmware and\\configuration},
  17.35/{Compliance evidence\\and audit trail}}{
  \node[unit, text width=3.25cm, draw=dcSec!45] at (\x,8.08) {\t};}

\draw[draw=dcWarm!45, line width=0.7pt, fill=dcWarm!6, rounded corners=4pt]
     (0,0.50) rectangle (20.70,1.90);
\fill[dcWarm, rounded corners=2.5pt] (0,1.46) rectangle (20.70,1.90);
\fill[dcWarm] (0,1.46) rectangle (20.70,1.76);
\node[zlab] at (0.12,1.68)
     {L5--L6\ \ Workload orchestration, monitoring and control};
\foreach \x/\t in {%
  2.05/{Schedulers, job queues,\\checkpoint services},
  7.05/{Building management\\system},
  12.05/{Infrastructure\\management platform},
  17.35/{Supervisory control\\and digital twin}}{
  \node[unit, text width=3.25cm, draw=dcWarm!45] at (\x,0.98) {\t};}

\foreach \x in {1.65,5.82,10.70,15.10,18.90}{
  \draw[ctrl] (\x,1.90) -- (\x,\zb);
  \draw[seclink] (\x,7.60) -- (\x,\zt);}
\node[flab, text=dcSec, anchor=west] at (11.00,7.37)
     {authenticated management plane};
\begin{scope}[shift={(0.10,-0.42)}]
  \foreach \i/\c/\t in {0/dcGrid/{Grid supply},
                        1/dcOps/{Electrical distribution},
                        2/dcSec/{Heat carried from the chip},
                        3/dcEnv/{Water and heat rejection},
                        4/dcWarm/{Heat exported for reuse}}{
    \draw[line width=1.1pt, draw=\c] ({\i*3.45},0) -- ({\i*3.45+0.50},0);
    \node[font=\fontsize{6.4}{7.4}\selectfont, text=dcInk, anchor=west]
         at ({\i*3.45+0.62},0) {\t};}
  \draw[line width=0.55pt, draw=dcRule, densely dashed] (17.25,0) -- (17.75,0);
  \node[font=\fontsize{6.4}{7.4}\selectfont, text=dcInk, anchor=west]
       at (17.87,0) {Telemetry, control and management};
\end{scope}

\end{tikzpicture}}
\caption{Reference plant of an accelerator-dense hyperscale campus,
drawn as a process flow.}
\label{fig:reference_architecture}
\end{figure*}

\figref{fig:reference_architecture} draws the reference plant as a process flow, from the grid connection at one boundary to the water source and heat offtake at the other, with the compute halls between them and two management layers spanning everything. \tabref{tab:layers} fixes the layer numbering used as shorthand for the rest of the paper, so that a statement such as this intervention moves burden from L2 to L1 means a thermal decision has been paid for in the electrical system. It also records where a failure at each layer is first observed, which is not always where it originated, and the domain under which \secref{sec:challenges} takes that layer up.

Supply arrives on a transmission or sub-transmission circuit, passes through a switchyard into an on-site substation stepping it down to roughly 13.8 to 34.5~kV, and reaches the point of common coupling that closes L0, where metering, protection and the agreed ride-through behavior sit and where the facility stops being a building and becomes a grid asset \cite{9984210}. L0 is also the slowest layer to change, because interconnection capacity is allocated through a study queue measured in years \cite{council2024assessment, iea2025transmission}. Within L1, unit substations step the supply to 415~V, switchgear divides it into redundant paths, and uninterruptible supplies backed by battery storage carry the load for the seconds to minutes standby generation needs to start, before busway and rack distribution reach the racks \cite{9984210}. Redundancy follows the Uptime Institute Tier classes, concurrently maintainable at Tier III and fault tolerant at Tier IV \cite{uptime_tier_standard}; both were defined for conventional densities, and once a rack draws more than 100~kW the redundant path must independently carry that power, doubling transformer rating, busbar cross-section and battery capacity \cite{ai_load_dynamics_2025}. Two properties of L1 recur throughout this review. Almost every interface is a power electronic converter, so the campus presents to the grid as a large, fast, converter-dominated load with no inherent mechanical inertia \cite{9638094, 10255103}; and those converters are network-attached and remotely manageable, which places the electrical plant inside the cyber-physical attack surface \cite{huang2021data}.

Every watt delivered to a processor leaves it as heat, so L2 is sized by
L1 and inherits all of its growth. Heat is captured at the package by
cold plates, carried by a secondary loop to coolant distribution units
beside the racks, transferred across plate heat exchangers to a primary
loop, and rejected at the site boundary. The four capture architectures
in use occupy distinct density bands \cite{alkez2025cooling,
ashrae_tc9_2021}: air cooling becomes impractical above roughly 30 to
35~kW per rack, rear-door heat exchangers reach about 40~kW without any
liquid connection inside the server, direct-to-chip cold plates support
up to roughly 200~kW, and immersion supports higher densities still.
Rejection is where the environmental domain enters the plant. An
evaporative path sends the primary loop to cooling towers, which consume
water drawn from a river, an aquifer or a municipal supply and treated
on site, replacing what evaporates from a make-up stream and returning a
blowdown stream under a discharge permit; a dry path uses air-cooled
exchangers that consume no water and spend fan and compressor energy
instead; and where a year-round offtaker exists, part of the captured
heat leaves as useful energy. That single choice between evaporative and
dry rejection is the origin of the energy and water trade-off examined
in \secref{sec:op_challenges} and \secref{sec:env_challenges}.

L3 and L4 hold the accelerator racks and the fabric that keeps them
synchronized. Per-accelerator thermal design power rose from about
300~W to the kilowatt class in four generations, and rack density,
effectively flat for two decades, rose by more than an order of
magnitude in five years \cite{10227588, nvidia_dgx_superpod_h100}, which
is why facility energy models built on the previous hardware generation
transfer poorly to this one \cite{dayarathna2016survey}. The failure
modes that matter at L3 are node failure and silent data corruption,
because a synchronous job loses all work done since its last checkpoint
when either occurs \cite{kokolis2025reliability}. The fabric descends
from the folded Clos topologies of commodity data center networks
\cite{alfares2008fattree, singh2015jupiter} and is two-tier: a dedicated
interconnect inside a rack-scale group provides hundreds of gigabytes
per second per device, while an InfiniBand or high-speed Ethernet fabric
between groups provides far less \cite{wu2025alltoall}. That gap of
roughly two orders of magnitude is the principal reason very large
clusters do not scale linearly, and it reaches outside the halls twice
over. Communication phases are when accelerators are least busy, so the
structure imprints a repeating pattern of compute peaks and
communication troughs on the campus power profile \cite{zero2020}; and
because transceivers and switch silicon carry their own lead times, the
fabric is a third independent constraint on how quickly a campus can be
commissioned \cite{wu2025alltoall}.

The three remaining layers do not sit in the flow because they act on
all of it. L5 decides what the hardware does, and three workload
paradigms share the plant: training is a single tightly coupled job
running for weeks, synchronous so that all devices change power state
together and stateful so that any failure costs the work done since the
last checkpoint \cite{kokolis2025reliability, jiang2023checkpoint};
inference serving is many short latency-sensitive requests that follow
human activity through the day and can be served from any region holding
the model \cite{taws2025}; and conventional batch work supplies the
flexibility training does not, which is what makes grid-interactive
operation possible without touching the training job. L6 makes the plant
observable and actuable, aggregating temperature, power draw, coolant
flow, pressure and equipment health from thousands of points, with a
digital twin extending monitoring into prediction \cite{huang2021data,
chen2023advance}; architecturally it concentrates authority, holding the
ability to change setpoints, shed load, power off racks and adjust
cooling across every layer beneath it \cite{9933636}. L7 has no physical
position at all, which is why \figref{fig:reference_architecture} draws
it as a band spanning the rest, and in current practice it is delivered
largely from cloud infrastructure, with identity and access management,
event correlation, remote firmware and configuration management and
compliance evidence running off-site and reaching the plant over an
authenticated management plane. That is what makes the scope of this
review cyber-physical, because what matters is the part of the facility
where a digital compromise produces a physical, electrical or thermal
effect \cite{li2023critical}. A failure in this band is consequently
observed somewhere else, as an unauthorized control action at L1, L2 or
L6 rather than as a security event in its own right.

\begin{table*}[t]
\centering
\caption{Layer numbering used throughout this review.}
\label{tab:layers}
\footnotesize
\begin{tabular}{@{}cL{0.24\linewidth}L{0.36\linewidth}L{0.26\linewidth}@{}}
\toprule
\hdr{Layer} & \hdr{Name} & \hdr{Failure first observed as} &
\hdr{Reviewed under} \\
\midrule
L0 & Utility interface & Grid event, interconnection delay &
Grid and energy \\
L1 & Facility electrical & Loss of load, power quality violation &
Operations, grid and energy \\
L2 & Thermal & Thermal throttling, hot spot, shutdown &
Operations, environment \\
L3 & Compute hardware & Node failure, silent data corruption &
Operations, environment \\
L4 & Network fabric & Collective communication stall, job slowdown &
Operations \\
L5 & Workload orchestration & Restart, queue backlog, missed deadline &
Operations, grid and energy \\
L6 & Monitoring and control & False or missing alarm, unsafe setpoint &
Security, operations \\
L7 & Security and governance & Intrusion, unauthorized control action &
Security \\
\bottomrule
\end{tabular}
\end{table*}

\subsection{Metrics and indicators for each component}
\label{subsec:arch_metrics}

Each component in \figref{fig:reference_architecture} is managed against
its own indicator, and \tabref{tab:metrics} maps those indicators onto
the plant. The basis column is deliberately uneven, because the
definitions come from different places: four indicators are
standardized, two are contractual, and the rest are operator practice
carrying no agreed definition. A dash marks a quantity that has no
indicator in current use, or one that is measured but not reported in
a form comparable across operators.

\begin{table*}[t]
\centering
\caption{Indicator used to manage each component of the plant in \figref{fig:reference_architecture}.}
\label{tab:metrics}
\footnotesize
\begin{tabular}{@{}L{0.170\linewidth}L{0.205\linewidth}L{0.090\linewidth}L{0.205\linewidth}L{0.205\linewidth}@{}}
\toprule
\hdr{Component} & \hdr{Indicator} & \hdr{Unit} & \hdr{Basis} & \hdr{Typical range} \\
\midrule
\multicolumn{5}{@{}l}{\bfseries L0 \ Utility interface}\\
Point of common coupling & Campus peak demand & MW &
Interconnection agreement & 50 and above \cite{TAKCI20253661} \\
Point of common coupling & Rate of change of demand & MW/min &
Operator practice; no agreed definition & --- \\
\addlinespace[2pt]
\multicolumn{5}{@{}l}{\bfseries L1 \ Facility electrical}\\
Whole electrical path & Power usage effectiveness & ratio &
ISO/IEC 30134-2 \cite{iso30134_2} & 1.1 to 1.6 \cite{shehabi2024lbnl} \\
Power and cooling path & Availability class & Tier &
Uptime Institute \cite{uptime_tier_standard} & Tier III to Tier IV \\
\addlinespace[2pt]
\multicolumn{5}{@{}l}{\bfseries L2 \ Thermal plant, water and heat offtake}\\
Cooling towers, make-up & Water usage effectiveness & L/kWh &
ISO/IEC 30134-9 \cite{iso30134_9} & 0 to 2 \cite{lei2022wue} \\
Heat offtake & Energy reuse factor & ratio &
ISO/IEC 30134-6 \cite{iso30134_6} & 0 to 0.4 \\
Heat capture architecture & Rack heat removal capability & kW/rack &
Vendor and ASHRAE guidance \cite{ashrae_tc9_2021} &
35 to 200 and above by architecture \cite{alkez2025cooling} \\
\addlinespace[2pt]
\multicolumn{5}{@{}l}{\bfseries L3 \ Compute hardware}\\
Rack & Rack power density & kW/rack &
Operator practice & 10 to over 130 \cite{ai_load_dynamics_2025} \\
Accelerator & Thermal design power & W/device &
Vendor documentation & 300 to about 1000 \cite{nvidia_dgx_superpod_h100} \\
Cluster & Effective training time ratio & ratio &
Operator practice \cite{kokolis2025reliability} & 0.7 to 0.95 \\
\addlinespace[2pt]
\multicolumn{5}{@{}l}{\bfseries L4 \ Network fabric}\\
Accelerator interconnect & Per-device bandwidth & GB/s &
Vendor documentation & Intra-node about two orders above inter-node
\cite{wu2025alltoall} \\
\addlinespace[2pt]
\multicolumn{5}{@{}l}{\bfseries L5 and L6 \ Orchestration and control}\\
Scheduler & Accelerator utilization & percent &
Operator practice; no agreed definition & --- \\
\addlinespace[2pt]
\multicolumn{5}{@{}l}{\bfseries Whole site}\\
Campus & Carbon usage effectiveness & kg~\COe/kWh &
ISO/IEC 30134-8 \cite{iso30134_8} & 0.02 to 0.7 \\
Campus & Cyber-physical exposure & --- &
No indicator in current use & --- \\
\bottomrule
\end{tabular}
\end{table*}

Five of these are standardized and carry most of the reporting weight,
so they are stated precisely here. Power usage effectiveness is the
ratio of total facility energy to the energy delivered to computing
equipment \cite{iso30134_2}:
\begin{equation}\label{eq:pue}
\mathrm{PUE} = \frac{E_{\mathrm{facility}}}{E_{\mathrm{IT}}} .
\end{equation}
Water usage effectiveness is the on-site water consumed per unit of
computing energy delivered, proposed by an industry consortium
\cite{greengrid_wue} and later standardized \cite{lei2022wue,
iso30134_9}:
\begin{equation}\label{eq:wue}
\mathrm{WUE} = \frac{V_{\mathrm{water}}}{E_{\mathrm{IT}}}
\qquad [\mathrm{L/kWh}] .
\end{equation}
Carbon usage effectiveness attaches a grid carbon intensity $I(t)$ to
consumption and is meaningful only when integrated over time rather than
computed from an annual average \cite{iso30134_8}:
\begin{equation}\label{eq:cue}
\mathrm{CUE} = \frac{\displaystyle\int_{0}^{T} P_{\mathrm{facility}}(t)\,I(t)\,\mathrm{d}t}
                    {\displaystyle\int_{0}^{T} P_{\mathrm{IT}}(t)\,\mathrm{d}t}
\qquad [\mathrm{kg\,\COe/kWh}] .
\end{equation}
Energy reuse factor credits heat exported for use elsewhere
\cite{iso30134_6}:
\begin{equation}\label{eq:erf}
\mathrm{ERF} = \frac{E_{\mathrm{reused}}}{E_{\mathrm{facility}}} .
\end{equation}
Effective training time ratio measures how much of the accelerator time
purchased is converted into training progress, and is the reliability
indicator that matters for large synchronous jobs
\cite{kokolis2025reliability}:
\begin{equation}\label{eq:ettr}
\mathrm{ETTR} = \frac{T_{\mathrm{productive}}}
        {T_{\mathrm{productive}} + T_{\mathrm{checkpoint}}
         + T_{\mathrm{restart}} + T_{\mathrm{idle}}} .
\end{equation}

Each has a known weakness. \eqnref{eq:pue} improves when the computing
equipment itself becomes less efficient, because its denominator is
computing energy rather than useful work. \eqnref{eq:wue} counts only
on-site water, ignoring what is embedded in off-site generation and in
hardware manufacture, and because it shares a denominator with
\eqnref{eq:pue} while having an opposed numerator under most cooling
choices, the two cannot generally be minimized together.
\eqnref{eq:cue} is usually computed from annual averages, which conceals
the hourly mismatch between clean supply and demand, a distinction
\secref{sec:grid_challenges} returns to. \eqnref{eq:erf} rewards exported
heat without asking whether a year-round offtaker exists, and
\eqnref{eq:ettr} is invisible to facility and sustainability reporting
altogether.

Two gaps are structural rather than particular to any one indicator, and
they motivate the composite index of
\secref{subsec:imd_governance}. None of these metrics contains a term
for embodied emissions, so a facility can improve every one of them by
replacing hardware more often. And none contains a term for
cyber-physical exposure, so a facility that consolidates control into a
single unprotected management platform scores exactly the same as one
that segments it properly.

\section{Cross-domain challenges in hyperscale AI data centers}\label{sec:challenges}

\subsection{Operational challenges}
\label{sec:op_challenges}

Accelerator-dense AI facilities face a smaller number of tightly coupled operational constraints than a long technology-by-technology discussion suggests. Table~\ref{tab:op_challenges_condensed} consolidates the representative evidence into five challenge groups. The table records the physical or organizational source of each constraint, the principal evidence reported in the literature, the indicators by which the constraint can be observed, and representative supporting references.

\begin{table*}[htpb]
\centering
\begin{threeparttable}
\caption{Operational challenges for accelerator-dense AI data centers}
\label{tab:op_challenges_condensed}
\scriptsize
\setlength{\tabcolsep}{3.2pt}
\renewcommand{\arraystretch}{1.08}
\begin{tabular}{@{}L{0.145\textwidth}L{0.185\textwidth}L{0.390\textwidth}L{0.115\textwidth}L{0.115\textwidth}@{}}
\toprule
\hdr{Challenge} &
\hdr{Primary source of constraint} &
\hdr{Representative evidence and operational consequence} &
\hdr{Key indicators} &
\hdr{Supporting references} \\
\midrule

Power-density and thermal limits &
Accelerator power scaling, rack-scale integration, and synchronized
training phases &
Rack demand has moved from the 7--10~kW range of conventional CPU-era
deployments into the 100~kW class for current rack-scale AI systems.
The associated chip heat flux exceeds the practical range of
conventional air cooling, while synchronized compute and communication
phases produce rapid power and thermal transitions. The resulting limits
appear as reduced electrical headroom, thermal throttling, hot spots,
and the need for liquid-assisted cooling. &
kW/rack; W/cm\textsuperscript{2}; inlet/junction temperature; power
slew rate &
\cite{10227588,nvidia_dgx_superpod_h100,ai_load_dynamics_2025,
ashrae_tc9_2021,alkez2025cooling,chen2025electricity} \\

Cooling-resource and serviceability trade-offs &
Transition from air cooling to liquid and evaporative or dry heat
rejection &
Cooling architecture changes both resource dependence and maintenance
requirements. Evaporative rejection lowers cooling electricity but
consumes water, whereas low-water or dry rejection can increase
electrical demand. Liquid systems add pumps, coolant distribution units,
fluid-quality requirements, leak exposure, and service procedures that
are absent from conventional air-cooled racks. Water availability can
therefore become an operating limit rather than only an environmental
consideration. &
PUE; WUE; annual water consumption; coolant flow/pressure; cooling
availability &
\cite{lei2022wue,shehabi2024lbnl,siddik2021erl,alkez2025cooling,
chen2025electricity} \\

Reliability and maintainability &
Long-running stateful training, large component counts, tightly coupled
accelerators and network fabrics, and limited maintenance windows &
Large training jobs experience repeated accelerator, memory, network,
storage, and communication failures, while silent data corruption can
remain undetected by ordinary utilization metrics. Frequent
checkpointing limits lost progress but consumes storage and I/O
capacity. Continuous multi-week jobs and liquid-cooling dependencies
also make planned maintenance harder to schedule without affecting
available compute capacity. &
ETTR; MTBF; MTTR; restart count; checkpoint interval; hardware/network
error rate &
\cite{kokolis2025reliability,jit_checkpoint2024,jiang2023checkpoint,
schroeder2010hpcfailures,bytedance2025robust,uptime_tier_standard} \\

Scaling and commissioning constraints &
Mismatch among power-infrastructure, semiconductor, construction, and
network-fabric expansion timescales &
Facility growth can be delayed even when floor space is available.
Transformer and substation-equipment lead times have extended from
months toward multi-year planning horizons in some markets; accelerator
packaging and memory supply can become independently binding; and
inter-node bandwidth limits reduce the benefit of adding devices when
communication occupies a larger fraction of training time. The binding
constraint can therefore shift between electrical infrastructure,
hardware supply, and communication fabric during the same project. &
Transformer lead time; commissioning delay; accelerator availability;
bisection bandwidth &
\cite{cisa2024transformer,iea2025transmission,chen2025electricity,
mavani2024artificial,wu2025alltoall,kokolis2025reliability} \\

Workforce and operational integration &
Convergence of IT, OT, electrical systems, liquid cooling, and
large-scale AI infrastructure operations &
Operating teams must diagnose faults that cross server, network,
electrical, cooling, and control-system boundaries, but the required
skills do not align with a single traditional facilities or IT role.
Recruitment and retention limitations therefore affect maintenance
quality, fault diagnosis, recovery time, and the rate at which new
high-density technologies can be commissioned safely. &
FTE/MW; vacancy rate; time to fill; training/certification coverage;
MTTR &
\cite{uptime2023staffing,uptime2024survey,alkez2025cooling,
chen2025electricity,shehabi2024lbnl} \\

\bottomrule
\end{tabular}
\begin{tablenotes}
\scriptsize 
\item[*] Reported values are representative of the cited literature and should not be interpreted as universal design thresholds.
\end{tablenotes}
\end{threeparttable}
\end{table*}

The evidence in Table~\ref{tab:op_challenges_condensed} indicates that the operational problem is best understood as a migration of the binding constraint rather than as five independent failure categories. Higher accelerator density first shifts the facility limit away from floor area toward electrical delivery and heat removal; because large training jobs execute in synchronized phases, the relevant design condition is not only average rack demand but also the simultaneous electrical and thermal change imposed by the workload. Moving from air to liquid cooling raises the achievable heat-removal capacity, but it also introduces pumps, coolant distribution units, fluid chemistry, quick-disconnects, and new maintenance dependencies. Heat rejection then links availability to local water and electrical resources: a cooling mode selected to reduce water use can consume more electricity, while an energy-efficient evaporative mode can become unavailable during water restrictions. Reliability is similarly system-level rather than component-level. A fault in one accelerator, memory device, network link, storage path, or cooling element can interrupt a stateful job distributed across many devices, and the usual mitigation mechanisms consume resources of their own through checkpoint traffic, redundant capacity, and recovery time. Maintenance must therefore compete with continuous compute demand instead of fitting into a natural idle period. Scaling adds a different timescale mismatch: accelerator generations can change faster than transformers, substations, construction, cooling plant, advanced packaging, memory supply, and network fabrics can be expanded, so additional compute hardware does not guarantee usable compute capacity. Workforce capability acts across all of these constraints because diagnosis and recovery increasingly require simultaneous knowledge of computing, networking, electrical systems, thermal systems, and operational technology. The practical operating ceiling is therefore set by whichever resource becomes binding first, and correcting one constraint can expose the next. This coupled behavior is the main operational difficulty of accelerator-dense AI data centers and is more informative than treating power, cooling, reliability, scaling, and staffing as isolated checklist items.

\subsection{Grid and energy interface challenges}
\label{sec:grid_challenges}

Accelerator-dense AI data centers introduce grid challenges on both operational and planning timescales. Table~\ref{tab:grid_challenges_condensed} groups the evidence into four recurring problems: fast electrical dynamics, capacity and interconnection limits, renewable-energy mismatch, and barriers to coordinated grid participation. The table separates the physical source of each problem from its measurable grid consequence and supporting evidence.

\begin{table*}[htpb]
\centering
\begin{threeparttable}
\caption{Grid and energy interface challenges for accelerator-dense AI data centers}
\label{tab:grid_challenges_condensed}
\scriptsize
\setlength{\tabcolsep}{3.0pt}
\renewcommand{\arraystretch}{1.08}
\begin{tabular}{@{}L{0.13\textwidth}L{0.17\textwidth}L{0.35\textwidth}L{0.13\textwidth}L{0.17\textwidth}@{}}
\toprule
\hdr{Challenge} &
\hdr{Primary source of constraint} &
\hdr{Representative evidence and grid consequence} &
\hdr{Key indicators} &
\hdr{Supporting references} \\
\midrule

Fast load dynamics, protection, and power quality &
Synchronized workload transitions; converter-dominated server, UPS,
storage, and cooling interfaces; autonomous transfer and protection logic &
Large AI loads can change rapidly as jobs start, stop, checkpoint, or
move between compute and communication phases. The resulting behavior can
increase reserve requirements, complicate short-term forecasting, alter
frequency and voltage response, and create abrupt demand loss during
protective transfer or reconnection. Converter aggregation also introduces
harmonic, reactive-power, and low-system-strength concerns for which
hyperscale field measurements remain limited. &
MW/s; RoCoF; $\Delta V$; THD; power factor; MVAr; trip and reconnection
behavior &
\cite{chen2025electricity,TAKCI20253661,ai_load_dynamics_2025,
ko2025wide,9773216,al2025programmable,10255103,9638094,9939785,
9281562,al5101561data,WANG2025120137,kwon2025operational} \\
\addlinespace

Capacity, interconnection, and infrastructure limits &
Rapid concentration of hundreds of megawatts at individual sites;
substation and transmission limits; long transformer, permitting, and
construction times &
Campus demand can reach a scale at which local substations, upstream
transmission, generation adequacy, and contingency margins become binding.
Transformer shortages and multi-year network-development timelines do not
align with data-center construction or accelerator-refresh cycles, while
interconnection studies and permitting add further delay. Geographic
clustering can therefore make connection capacity, rather than available
land or servers, the limiting resource. &
PCC MW/MVA; available connection capacity; queue duration; transformer
lead time; congestion; reserve margin &
\cite{chen2025electricity,shehabi2024lbnl,council2024assessment,
cisa2024transformer,iea2025transmission,sheth2025grid,10227588,
10392731,agarwal2021redesigning} \\
\addlinespace

Renewable integration and temporal mismatch &
Continuous compute demand combined with variable on-site or contracted
renewable generation and finite storage duration &
Co-location with solar or wind can reduce delivery distance but does not
make generation coincide with compute demand. Surplus production can create
reverse flow, voltage rise, or curtailment, while renewable deficits return
balancing responsibility to the bulk grid. Multi-hour or multi-day autonomy
requires storage or firm generation at a scale that becomes expensive and
space intensive for hyperscale loads. &
Hourly renewable match; reverse-flow MW; curtailment; storage MWh and
SoC; net-load ramp; grid import/export &
\cite{10227588,ORO2015429,6724106,agarwal2021redesigning,
KHAN2022320,sheth2025grid,chen2025electricity,TAKCI20253661} \\
\addlinespace

Market, contractual, and coordination barriers &
Strict service-level requirements; split authority between facility
operators and tenants; incomplete visibility; jurisdiction-specific grid
codes and market rules &
The physical ability to modulate load does not automatically create a
dispatchable grid resource. Operators can lack authority to alter tenant
workloads, may assign greater value to uptime than market revenue, and may
face unclear baselines, telemetry requirements, settlement rules, or
eligibility for ancillary services. Cross-jurisdiction differences also
make a common operating model difficult for globally distributed fleets. &
Available flexible MW; response duration; SLA headroom; telemetry
availability; market eligibility; participation revenue &
\cite{TAKCI20253661,10255103,al2025programmable,lam2021data,
8736766,council2024assessment,ferc2222,ALBERINI2023107039,
coche2024unravelling} \\

\bottomrule
\end{tabular}
\begin{tablenotes}
\scriptsize 
\item[*] Reported values are representative of the cited literature and should not be interpreted as universal design thresholds.
\end{tablenotes}
\end{threeparttable}
\end{table*}

The grid problem is therefore not simply high electricity consumption. Compute software now determines part of the electrical behavior seen at the point of common coupling, so workload orchestration, UPS control, storage dispatch, cooling operation, and protection logic can create grid events on different timescales. This makes the load partly software-defined and reduces the usefulness of conventional assumptions that large industrial demand changes slowly and predictably. The same facility can also move between being a planning problem and a dynamic problem: transmission or substation capacity may limit whether the site can connect at all, while synchronized workload changes determine how an already-connected site behaves during normal operation or a disturbance. Renewable procurement adds a second mismatch because annual clean-energy volume does not remove the hourly need for firm supply, transmission, and balancing. Storage can reduce that mismatch over limited durations, but the energy required for extended autonomy scales directly with campus demand. These physical constraints are compounded by an observability and control gap. Much of the internal logic that governs load shedding, backup transfer, job scheduling, and reconnection is behind the meter and is not visible to the system operator. At the same time, contractual control of compute may reside with tenants rather than the facility operator. As a result, a data center can possess substantial technical flexibility while remaining an uncertain resource for planning or real-time operation. Evidence for aggregate demand and capacity growth is stronger than direct hyperscale field evidence for harmonics, reactive-power behavior, and correlated trip/reconnection dynamics; the latter remain supported mainly by modeling and transferred power-electronics evidence. The evidence base also has an important asymmetry: regional demand growth, interconnection delays, and infrastructure limits are documented directly, whereas hyperscale harmonic behavior, reactive-power response, and correlated protection actions are still supported more heavily by models and adjacent converter-dominated systems. This measurement gap limits accurate dynamic models exactly where the electrical scale of new AI campuses makes those models increasingly necessary.

\subsection{Environmental and sustainability challenges}
\label{sec:env_challenges}

Environmental impacts extend across electricity supply, local water systems, semiconductor manufacturing, hardware replacement, and end-of-life material flows. Table~\ref{tab:env_challenges_condensed} condenses the evidence into four problems that cannot be represented adequately by facility energy efficiency alone: lifecycle carbon accounting, regional water pressure, growth-driven rebound, and material turnover.

\begin{table*}[htpb]
\centering
\begin{threeparttable}
\caption{Environmental and sustainability challenges for Hyperscale data centers.}
\label{tab:env_challenges_condensed}
\scriptsize
\setlength{\tabcolsep}{3.0pt}
\renewcommand{\arraystretch}{1.08}
\begin{tabular}{@{}L{0.13\textwidth}L{0.17\textwidth}L{0.35\textwidth}L{0.13\textwidth}L{0.17\textwidth}@{}}
\toprule
\hdr{Challenge} &
\hdr{Primary source of constraint} &
\hdr{Representative evidence and environmental consequence} &
\hdr{Key indicators} &
\hdr{Supporting references} \\
\midrule

Lifecycle carbon and incomplete Scope~3 visibility &
Electricity use is measured more consistently than emissions from chip
fabrication, server production, construction, logistics, replacement,
and end-of-life processing &
Operational carbon can fall as grids decarbonize while embodied emissions
remain material because advanced accelerator fabrication and frequent
hardware replacement carry manufacturing burdens. Supplier boundaries,
lifetime assumptions, and product-level disclosure remain inconsistent,
which limits comparison of full lifecycle performance across facilities. &
Scope~1--3 CO\textsubscript{2}e; product carbon footprint; hardware
service life; hourly carbon-free-energy fraction &
\cite{ghgprotocol2011,schneider2025lifecycle,nvidia_hgx_h100_pcf,
patterson2022carbon,luccioni2023estimating,chen2025electricity,
shehabi2024lbnl} \\
\addlinespace

Regional water availability and cumulative watershed demand &
Evaporative heat rejection, climate, local source availability, and
geographic clustering of large facilities &
Cooling water is a local resource constraint rather than a global average.
Evaporative systems can consume a large fraction of withdrawn water, and
several facilities drawing from the same municipal system or watershed can
create cumulative demand not represented by a single-site efficiency
metric. Low-water cooling can reduce consumption but may increase
electricity use depending on climate and heat-rejection design. &
WUE; annual withdrawal and consumption; source type; watershed
availability; cooling-mode electricity &
\cite{siddik2021erl,lei2025water,lei2022wue,shehabi2024lbnl,
alkez2025cooling,chen2025electricity} \\
\addlinespace

Rebound and growth beyond efficiency gains &
Falling energy per unit of compute combined with larger models, more
experiments, expanded inference demand, and growing installed capacity &
Improved PUE, accelerator efficiency, and algorithms reduce the resource
cost of individual computation but do not guarantee lower total
electricity use. Aggregate demand can continue rising when lower unit cost
supports more training, larger deployments, and wider inference use, making
absolute consumption a separate quantity from efficiency. &
kWh per compute unit; total TWh; PUE; compute growth rate; model scale;
inference volume &
\cite{masanet2020recalibrating,shehabi2024lbnl,chen2025electricity,
patterson2022carbon,thompson2020computational,schwartz2020greenai,
strubell2019energy,wu2022sustainableai,luccioni2023estimating} \\
\addlinespace

Electronic waste, short refresh cycles, and circularity &
Rapid accelerator generations; tightly integrated packaging; proprietary
cooling components; uncertain reuse and recovery pathways &
Successive accelerator generations can make still-functional equipment
economically unattractive for frontier workloads before the end of its
technical life. Advanced packaging limits component-level separation, and
liquid-cooling hardware adds additional material and fluid streams.
Data-center-specific retirement quantities and recovery rates remain
poorly disclosed. &
Hardware lifetime; retired mass; reuse rate; formal recycling rate;
recovered material fraction &
\cite{forti2024global,schneider2025lifecycle,mavani2024artificial,
nvidia_hgx_h100_pcf,shehabi2024lbnl,ghgprotocol2011} \\

\bottomrule
\end{tabular}

\begin{tablenotes}
\scriptsize 
\item[*] Whole-economy e-waste statistics are
included only as context for the processing system into which retired
accelerator hardware enters; they do not quantify the data-center share.
\end{tablenotes}
\end{threeparttable}
\end{table*}

The environmental difficulty is primarily one of boundary selection. A facility can report a low PUE while consuming substantial water, operate on a low-carbon grid while replacing high-embodied-carbon hardware frequently, or reduce water consumption by moving to a cooling mode that raises electricity demand. Carbon, water, and materials also act at different spatial and temporal scales. Grid emissions vary by hour and region; water consequences depend on the local source and competing users; and semiconductor and equipment emissions occur through international supply chains before the facility begins operation. These differences make a single facility-average metric unsuitable for determining whether an intervention reduces total environmental burden. Efficiency creates a second accounting problem because a lower resource requirement per unit of compute is not equivalent to a lower absolute requirement. Historical efficiency gains restrained data-center electricity growth for a period, but current AI expansion adds new training and inference demand faster than facility efficiency alone can bound it. Hardware replacement creates the same distinction between unit efficiency and total burden: newer accelerators can reduce operational energy per computation while shortening the effective service life of the previous generation and moving emissions and materials toward manufacturing and disposal. Water adds a further local constraint because national totals can conceal concentrated withdrawals in a single watershed. The evidence therefore supports lifecycle, temporal, and geographic accounting rather than optimization around one headline number. It also exposes an important data limitation: operational electricity is measured comparatively well, while supplier emissions, accelerator retirement volumes, reuse pathways, and site-level water consumption are disclosed much less consistently. Environmental comparison between AI facilities remains uncertain until those boundaries and measurement practices become more comparable.

\subsection{Cyber-physical security challenges}
\label{sec:cps_challenges}

The relevant security boundary for an AI data center extends beyond servers and enterprise networks to the systems that control electricity, cooling, environmental conditions, physical access, and infrastructure management. Table~\ref{tab:cps_challenges_condensed} organizes the main cyber-physical problems into device and protocol exposure, concentration of control authority, shared-responsibility boundaries, and IT/OT operational mismatch. The references include data-center-specific studies together with building-automation and industrial-control evidence where direct hyperscale incident data are unavailable.

\begin{table*}[htpb]
\centering
\begin{threeparttable}
    
\caption{Cyber-physical security challenges for
hyperscale data centers.}
\label{tab:cps_challenges_condensed}
\scriptsize
\setlength{\tabcolsep}{3.0pt}
\renewcommand{\arraystretch}{1.08}
\begin{tabular}{@{}L{0.13\textwidth}L{0.17\textwidth}L{0.35\textwidth}L{0.13\textwidth}L{0.17\textwidth}@{}}
\toprule
\hdr{Challenge} &
\hdr{Primary source of constraint} &
\hdr{Representative evidence and cyber-physical consequence} &
\hdr{Key indicators} &
\hdr{Supporting references} \\
\midrule

Device, network, and protocol exposure &
Large populations of embedded sensors and controllers; IT/OT convergence;
legacy or lightweight protocols; remote monitoring and maintenance paths &
Building and facility control networks can contain devices with weak
authentication, limited update capability, exposed management interfaces,
or protocols designed for trusted networks. A compromised endpoint can
therefore provide a route toward cooling, power, or safety equipment, while
flat connectivity increases the scope of lateral movement. &
Externally reachable OT assets; authenticated-device fraction; unsupported
firmware; segmentation violations; anomalous commands; protocol use &
\cite{li2023critical,humayed2017cpssurvey,9860057,su13105495,
siddeswaran2017and,7805265,electronics13163229,awuson2021facilitate,
10545575,patil2024enhancing,9737386,nist80082r3,iec62443} \\
\addlinespace

Control-plane and application concentration &
DCIM/BMS supervisory authority, web/API access, centralized telemetry,
automated analytics, digital twins, and learned decision support &
A management platform can observe and actuate many physical subsystems from
one interface, so compromise or misconfiguration can propagate beyond one
device. Automated analytics add another dependency because poisoned or
misleading telemetry can suppress a real fault, create a false alarm, or
drive an unsafe control recommendation. Workload-induced thermal behavior
also creates a path from software activity to physical conditions. &
Privileged interfaces; command scope; failed authentication; configuration
drift; alarm consistency; model/data integrity; control-plane availability &
\cite{huang2021data,yeruva2023monitoring,gardois2025depth,
mohammadi2025confexp,9407172,chen2023advance,data_poisoning,
zhang2021data,chinthamu2025data,kumar2024rule,ren2021synergy,
9933636} \\
\addlinespace

Multi-tenant, third-party, and responsibility gaps &
Division of facility, tenant, network, maintenance, physical-security, and
compliance responsibilities across different organizations &
Provider and tenant controls meet at shared power, cooling, networking, and
management boundaries. Remote vendors, maintenance devices, tenant
monitoring equipment, and externally supplied hardware extend the trust
boundary, while unclear ownership can leave access, patching, monitoring,
and incident-handling tasks unassigned or duplicated. &
Third-party accounts; privileged-session count; unmanaged devices; tenant
network paths; physical-access exceptions; unresolved control ownership &
\cite{8249113,oladosu2022revolutionizing,alnajrani2020privacy,
8736766,10674732,9497845,huang2021data,10392731,sankar2023ai,
9793366,9810039} \\
\addlinespace

IT/OT operational mismatch and incident response &
Long-lived control equipment, restricted maintenance windows, different
safety and availability priorities, human error, and fragmented security
operations &
Enterprise practices such as frequent patching, rebooting, or rapid
isolation cannot always be applied directly to equipment controlling live
electrical and thermal processes. Delayed updates increase exposure, while
high alarm volume and limited cross-domain expertise make it difficult to
distinguish a cyber event from an equipment or process fault. Recovery also
requires coordination between facilities, IT, security, and external
service providers. &
Patch age; unsupported assets; mean time to detect/respond; alarm volume;
cross-domain playbook coverage; exercise frequency &
\cite{nist80082r3,iec62443,alladi2020ics,wang2021comprehensive,
9826735,siddeswaran2017and,katal2023energy,8736766,
langner2011stuxnet,case2016ukraine} \\

\bottomrule
\end{tabular}

\begin{tablenotes}
\scriptsize 
\item[*] Industrial-control and smart-building
evidence is used where the same protocols, controller classes, management functions, or physical processes transfer to data-center power and cooling systems.
\end{tablenotes}
\end{threeparttable}
\end{table*}

The defining security issue is the conversion of a digital action into a physical consequence. A conventional information-security event can often be contained by isolating or restarting a host, whereas the same response may be unsafe when the affected asset regulates coolant flow, switchgear, UPS operation, or environmental conditions. This difference makes availability and process state part of the security problem itself. Connectivity then amplifies the consequence: embedded devices and legacy protocols provide possible entry points, centralized management systems concentrate authority, and remote administration connects those systems to enterprise and external networks. An attacker does not need to damage equipment directly if false telemetry, suppressed alarms, or altered setpoints can cause the physical process to move outside its allowable range. The growing use of predictive maintenance and automated analytics adds another dependency because the data used to detect failure can itself be manipulated. Organizational boundaries create a parallel weakness. Colocation tenants, facility operators, equipment vendors, network providers, and security teams can each own part of the control chain without any one party owning the complete cyber-to-physical failure path. Long equipment lifetimes and limited maintenance windows then allow known weaknesses to persist because patching or replacement can conflict with continuous operation. The evidence base requires careful interpretation: industrial-control incidents and building-automation studies establish the mechanisms by which digital compromise can affect physical systems, but publicly documented hyperscale AI data-center incidents remain sparse. That absence does not establish low exposure; it limits empirical estimates of probability, propagation time, and consequence. For a review of AI data centers, the supported claim is therefore that convergence of compute, facility control, remote connectivity, and automation creates credible cyber-physical paths whose data-center-specific frequency and severity are not yet measured well.


\section{Integrated Multi-Domain Data Center (IMD-DC) framework}\label{sec:imddc}

A hyperscale AI data center is often managed through separate operational, grid, environmental, and security functions even though these functions act on the same physical facility. The separation becomes limiting when an action taken for one objective changes the operating condition of another. Reducing evaporative cooling can lower water consumption while increasing electricity use \cite{lei2022wue,lei2025water}; tighter workload scheduling can improve accelerator utilization while sharpening the power transitions presented to the grid \cite{zero2020,ai_load_dynamics_2025}; earlier hardware replacement can reduce energy per unit of computation while increasing embodied emissions \cite{schneider2025lifecycle,gupta2021chasing}; and centralized infrastructure management can improve coordination while concentrating control authority \cite{huang2021data,li2023critical}. A framework intended for this class of facility therefore has to evaluate an intervention by its facility-wide consequences rather than by its initiating objective alone. The Integrated Multi-Domain Data Center framework (IMD-DC) is proposed as a supervisory decision structure for this purpose. It does not replace existing building management, workload orchestration, energy management, or security systems. Instead, those systems supply measurements and candidate actions to a common coordination layer. The framework follows a simple sequence: observe the four-domain state, identify the active condition, generate technically available responses, screen them for feasibility and cross-domain consequences, enforce external requirements, release an admissible action, and verify the observed outcome. The contribution is therefore the integration logic rather than a new cooling technology, dispatch algorithm, or intrusion detector. The intervention set is also facility dependent. A campus without battery storage, district heat export, or geographic workload mobility simply operates with a smaller action set. IMD-DC specifies how available interventions should be coordinated; it does not require every facility to deploy the same technologies. The framework is a proposal derived from the reviewed evidence and has not yet been validated as an operating campus controller.

\subsection{Framework architecture}
\label{subsec:imd_architecture}

\begin{figure*}[!t]
\centering
\begin{tikzpicture}[dcfig, x=1cm, y=1cm]

\node[dcbox, draw=dcInk, fill=dcWash, minimum width=12.8cm,
      minimum height=0.95cm, font=\scriptsize, align=center]
      (ext) at (7.0,7.35)
  {\textbf{EXTERNAL REQUIREMENTS}\ \ \textbar\ \ service-level agreements
   \ \textbar\ \ grid codes and market rules
   \ \textbar\ \ environmental permits and reporting
   \ \textbar\ \ cybersecurity policy\\[1pt]
   \dcsub{boundary conditions that determine which technically possible
   actions are permitted}};

\draw[rounded corners=2pt, draw=dcWarm, line width=0.9pt, fill=dcWarm!6]
      (0.60,4.25) rectangle (13.40,6.55);
\node[font=\bfseries\scriptsize, text=dcWarm] at (7.0,6.32)
     {BLOCK 4\ \ \ CROSS-DOMAIN COORDINATOR};

\node[dcbox, draw=dcWarm, fill=dcPaper, minimum width=2.25cm,
      minimum height=0.90cm, font=\dcs, text width=2.0cm]
     (s1) at (1.78,5.30) {\textbf{1}\\ identify active\\ condition};
\node[dcbox, draw=dcWarm, fill=dcPaper, minimum width=2.25cm,
      minimum height=0.90cm, font=\dcs, text width=2.0cm]
     (s2) at (4.38,5.30) {\textbf{2}\\ collect candidate\\ actions};
\node[dcbox, draw=dcWarm, fill=dcPaper, minimum width=2.25cm,
      minimum height=0.90cm, font=\dcs, text width=2.0cm]
     (s3) at (6.98,5.30) {\textbf{3}\\ screen technical\\ feasibility};
\node[dcbox, draw=dcWarm, fill=dcPaper, minimum width=2.25cm,
      minimum height=0.90cm, font=\dcs, text width=2.0cm]
     (s4) at (9.58,5.30) {\textbf{4}\\ check cross-domain\\ consequences};
\node[dcbox, draw=dcWarm, fill=dcPaper, minimum width=2.25cm,
      minimum height=0.90cm, font=\dcs, text width=2.0cm]
     (s5) at (12.18,5.30) {\textbf{5}\\ authorize and\\ release action};

\draw[dcflow] (s1) -- (s2);
\draw[dcflow] (s2) -- (s3);
\draw[dcflow] (s3) -- (s4);
\draw[dcflow] (s4) -- (s5);

\node[font=\dcs, text=dcRule] at (7.0,4.50)
     {effective \textbar\ feasible and mature enough \textbar\
      cross-domain admissible \textbar\ externally compliant};

\node[dcpanel={dcOps}{2.62cm}, minimum height=1.66cm, inner sep=3pt]
     (mO) at (2.05,2.95)
  {{\bfseries\dcs OPERATIONS}\\[1pt]
   {\dcs workload and power control, cooling, checkpointing,
    maintenance, redundant-path switching}};
\node[dcpanel={dcGrid}{2.62cm}, minimum height=1.66cm, inner sep=3pt]
     (mG) at (5.35,2.95)
  {{\bfseries\dcs GRID AND ENERGY}\\[1pt]
   {\dcs storage dispatch, demand response, ramp limiting,
    reactive support, microgrid operation}};
\node[dcpanel={dcEnv}{2.62cm}, minimum height=1.66cm, inner sep=3pt]
     (mE) at (8.65,2.95)
  {{\bfseries\dcs ENVIRONMENT}\\[1pt]
   {\dcs carbon-aware and water-aware operation, heat reuse,
    low-water modes, lifecycle decisions}};
\node[dcpanel={dcSec}{2.62cm}, minimum height=1.66cm, inner sep=3pt]
     (mS) at (11.95,2.95)
  {{\bfseries\dcs CYBER-PHYSICAL SECURITY}\\[1pt]
   {\dcs segmentation, access control, OT hardening,
    anomaly response, safe isolation}};

\draw[<->, line width=0.8pt, draw=dcInk] (2.05,3.78) -- (2.05,4.25);
\draw[<->, line width=0.8pt, draw=dcInk] (5.35,3.78) -- (5.35,4.25);
\draw[<->, line width=0.8pt, draw=dcInk] (8.65,3.78) -- (8.65,4.25);
\draw[<->, line width=0.8pt, draw=dcInk] (11.95,3.78) -- (11.95,4.25);

\node[font=\bfseries\dcs, text=dcRule, align=left, anchor=west] at (0.60,4.015)
     {BLOCK 3\\[-1pt]DOMAIN MODULES};
\node[font=\dcs, text=dcInk, fill=dcPaper, inner sep=1pt] at (7.0,4.015)
     {candidates $\uparrow$\ \ authorized action $\downarrow$};

\node[dcbox, draw=dcInk, fill=dcPaper, minimum width=12.8cm,
      minimum height=0.92cm, font=\scriptsize, align=center]
      (plant) at (7.0,1.12)
  {\textbf{BLOCK 1\ \ \ PHYSICAL HYPERSCALE AI DATA CENTER}\\[1pt]
   \dcsub{utility interface \textbar\ electrical \textbar\ thermal
   \textbar\ compute \textbar\ network \textbar\ workload orchestration
   \textbar\ monitoring and control}};

\draw[dcflow] (2.05,2.12) -- (2.05,1.58);
\draw[dcflow] (5.35,2.12) -- (5.35,1.58);
\draw[dcflow] (8.65,2.12) -- (8.65,1.58);
\draw[dcflow] (11.95,2.12) -- (11.95,1.58);

\node[dcbox, draw=dcInk, fill=dcWash, minimum width=12.8cm,
      minimum height=0.96cm, font=\scriptsize, align=center]
      (mon) at (7.0,-0.45)
  {\textbf{BLOCK 2\ \ \ MULTI-DOMAIN MONITORING}\\[1pt]
   \dcsub{operational state \textbar\ PCC and grid state
   \textbar\ energy, carbon, water and lifecycle
   \textbar\ OT and cyber-physical state}};

\draw[dcflow] (7.0,0.66) -- (7.0,0.04)
      node[midway,right,font=\dcs,text=dcInk,xshift=1pt] {measurements};

\node[dcbox, draw=dcWarm, fill=dcWarm!6, minimum width=3.20cm,
      minimum height=1.55cm, font=\dcs, text width=2.90cm, align=center]
      (ver) at (15.40,-0.45)
  {{\bfseries\dcs BLOCK 5\\ PERFORMANCE VERIFICATION}\\[2pt]
   observed response\\ per-domain indicators\\ optional aggregate index\\[2pt]
   \textcolor{dcWarm}{\textbf{assessment, not\\ control objective}}};

\draw[dcflow] (mon.east) -- (ver.west);

\draw[dcflow] (0.60,-0.45) -- (0.05,-0.45) -- (0.05,5.30) -- (0.60,5.30);
\node[font=\dcs, text=dcInk, rotate=90] at (-0.18,2.42)
     {measured multi-domain state};

\draw[dcflow] (ver.north) -- (15.40,5.85) -- (13.40,5.85);
\node[font=\dcs, text=dcInk, rotate=90] at (15.65,3.05)
     {verified outcome and updated evidence};

\end{tikzpicture}
\caption{Proposed architecture of Integrated Multi-Domain Data Center (IMD-DC) framework}
\label{fig:imd_framework_revised}
\end{figure*}
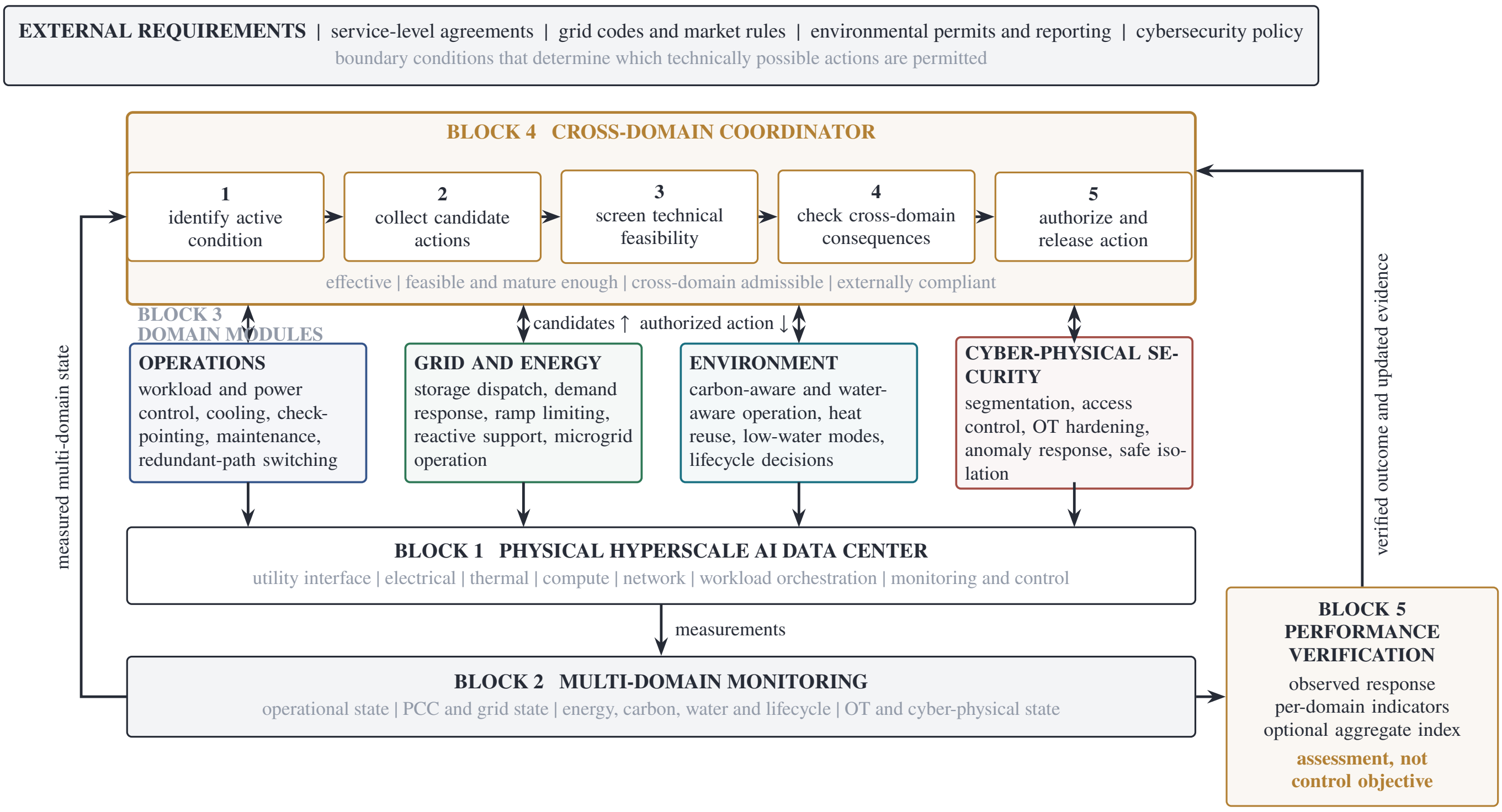

Figure~\ref{fig:imd_framework_revised} shows the complete architecture. Five
functional blocks form the closed loop. External requirements are shown above
the coordinator because they define the admissible operating space but are not
a physical domain.

\textbf{Block~1, the physical data center}, is the controlled plant, including
the utility interface, electrical distribution, cooling system, compute and network infrastructure, workload orchestration, and management and security systems.

\textbf{Block~2, multi-domain monitoring}, supplies the operational, grid, environmental, and cyber-physical state required to evaluate a proposed response.

\textbf{Block~3, the domain management modules}, generate candidate actions. Their role is to propose actions rather than execute them independently.

\textbf{Block~4, the cross-domain coordinator}, identifies the active condition, screens the available candidates, evaluates their effects outside the initiating domain, and authorizes an admissible response.

\textbf{Block~5, performance verification}, compares the intended and observed
outcomes and records whether improvement in one domain created a material penalty in another. Verification is used for assessment and model refinement, not as a real-time scalar objective.

\subsection{Multi-domain monitoring and candidate actions}
\label{subsec:imd_monitoring_actions}

The monitoring and action layers are summarized together in Table~\ref{tab:imd_monitor_actions}. This organization reflects their functional relationship: each domain contributes both the information needed to identify its present condition and the interventions that may be proposed when that condition becomes limiting. Point-of-common-coupling measurements are required for grid decisions because internal facility measurements alone cannot establish the ramp, voltage, frequency, or reactive-power behavior seen by the utility \cite{ai_load_dynamics_2025,kwon2025operational,al2025programmable}. Water measurements require source information and local scarcity context because the same withdrawal has different consequences in different basins \cite{siddik2021erl,lei2025water,mytton2021water}. Carbon information also has two distinct sources: operational emissions depend on time-resolved electricity use and grid carbon intensity, while embodied emissions depend on supplier and procurement information \cite{ghgprotocol2011,schneider2025lifecycle, nvidia_hgx_h100_pcf}. Cyber-physical monitoring must include both network activity and the control paths that can change electrical or thermal state \cite{nist80082r3,iec62443,li2023critical}.

\begin{table*}[!t]
\centering
\caption{Multi-domain state information and candidate actions used by
IMD-DC.}
\label{tab:imd_monitor_actions}
\scriptsize
\setlength{\tabcolsep}{3.0pt}
\renewcommand{\arraystretch}{1.08}
\begin{tabular}{@{}L{0.13\textwidth}L{0.31\textwidth}L{0.34\textwidth}L{0.16\textwidth}@{}}
\toprule
\hdr{Domain} &
\hdr{Monitored state} &
\hdr{Candidate actions} &
\hdr{Representative sources} \\
\midrule

Operations &
Rack and branch power; chip and inlet temperature; coolant flow, pressure,
and distribution-unit state; workload and checkpoint state; equipment
condition and available redundancy &
Workload placement or deferral; accelerator power capping; staggered job
start; cooling setpoint and flow adjustment; checkpoint control; predictive
maintenance; transfer to redundant electrical or coolant paths &
\cite{Seokjin2025alltoall,kokolis2025reliability,
jit_checkpoint2024,alkez2025cooling,chen2023advance} \\
\addlinespace

Grid and energy &
PCC active/reactive power; voltage; frequency; ramp rate; harmonic
distortion; UPS/BESS state of charge; on-site generation; available
flexibility and microgrid state &
UPS/BESS charging or discharging; demand response; ramp limiting;
reactive-power support; renewable-following load adjustment; controlled
islanding or reconnection where supported &
\cite{TAKCI20253661,10255103,vaidhynathan2025vulcan,
agarwal2021redesigning,ai_load_dynamics_2025} \\
\addlinespace

Environment &
Facility and IT energy; time-resolved grid carbon intensity; water withdrawal
and consumption by source; WUE; renewable availability; heat-reuse condition;
supplier embodied-carbon information; hardware service life &
Carbon-aware scheduling; water-aware cooling mode selection; low-water or
dry heat rejection; heat export; clean-energy matching; lifecycle-aware reuse,
refresh, and retirement decisions &
\cite{patterson2022carbon,lei2022wue,wahlroos2017utilizing,
huang2020prosumers,schneider2025lifecycle,forti2024global} \\
\addlinespace

Cyber-physical security &
OT traffic and protocol behavior; access and authentication events;
BMS/DCIM activity; device and firmware state; externally reachable
interfaces; anomaly and intrusion alerts &
Network segmentation; zero-trust access enforcement; OT/ICS hardening;
privilege restriction; command blocking; anomaly response; isolation or
failover of a compromised component &
\cite{nist800207,nist80082r3,iec62443,alladi2020ics,
humayed2017cpssurvey,li2023critical} \\

\bottomrule
\end{tabular}
\end{table*}
The domain modules do not execute these actions directly. They submit technically available responses to the coordinator. This prevents two modules from issuing incompatible commands and allows a condition originating in one domain to be addressed by an intervention originating in another. A water constraint, for example, can be addressed through cooling operation, workload timing, or geographic placement if those options exist. The value of the framework lies in comparing those alternatives before actuation rather than after an unintended secondary effect appears.

\subsection{Cross-domain coordination and decision}
\label{subsec:imd_coordinator}

The coordinator implements the sequence shown in Fig.~\ref{fig:imd_framework_revised}. It first identifies the condition that requires intervention and requests candidate actions from all modules capable of affecting it. Each candidate is then subjected to four admissibility checks. \emph{Efficacy} asks whether the action is expected to relieve the initiating condition. \emph{Technical feasibility and readiness} asks whether the facility possesses the required equipment, operating headroom, telemetry, and sufficiently mature implementation. \emph{Cross-domain admissibility} asks whether the same action creates an unacceptable consequence in another domain. \emph{External compliance} asks whether the action remains inside service, interconnection, environmental, market, and security requirements. Technology readiness can be represented using the established nine-level TRL scale where such a maturity screen is useful \cite{iso16290}, but IMD-DC does not require a single maturity threshold for all actions. For compact notation, let $\mathcal{A}(t)$ denote the candidate actions available at time $t$, and let $\chi_{\mathrm{eff}}$, $\chi_{\mathrm{tech}}$, $\chi_{\mathrm{cross}}$, and $\chi_{\mathrm{ext}}$ be binary screening functions that equal one when the corresponding check is satisfied. The admissible action set is
\begin{equation}
\label{eq:imd_feasible_revised}
\mathcal{F}(t)=\Bigl\{\,a\in\mathcal{A}(t)\;\Bigm|\;
\prod_{k\in\mathcal{K}}\chi_{k}(a,t)=1\,\Bigr\}
\end{equation}
Equation~\eqref{eq:imd_feasible_revised} is intentionally a screening rule rather than a cross-domain numerical optimization. The literature establishes the direction and relative severity of many interactions, but it does not provide site-independent effect sizes that justify combining operational, grid, environmental, and security consequences into one real-time objective. Candidate selection inside $\mathcal{F}(t)$ therefore uses site-specific priorities, measured operating data, and operator-approved decision rules. Where two candidates remain acceptable, the preferred action is the one that relieves the initiating condition with the smaller measured or conservatively estimated penalty elsewhere. Where the evidence cannot establish the direction of a secondary effect, that uncertainty is retained rather than converted into an assumed numerical benefit. The coordinator may also authorize a combined response when no single action is satisfactory. This is useful when an intervention removes one constraint but creates a manageable secondary burden. Automatic release must remain bounded by deterministic equipment, protection, and safety interlocks outside the coordination logic so that a coordinator fault cannot command an unsafe physical state \cite{alshiekh2018shielding,nist80082r3}. If $\mathcal{F}(t)$ is empty, the framework escalates the condition rather than relaxing a required check. An empty set indicates that the available operational actions cannot resolve the condition inside the approved operating space.

\subsection{Governance and performance verification}
\label{subsec:imd_governance}

External requirements enter IMD-DC as boundary conditions. Service-level agreements limit how much compute may be deferred or curtailed \cite{uptime_tier_standard,uptime2024survey}. Grid codes and interconnection requirements constrain protection, ride-through, islanding, and reconnection behavior \cite{ieee1547,nerc_cip,ferc2023}, while market rules determine whether technically available flexibility can be offered as an electricity product \cite{ferc2222,TAKCI20253661}. Facility and measurement standards define thermal and performance boundaries \cite{iso30134_2,iso30134_9,en50600,tia942,ashrae_tc9_2021}. Environmental permits and disclosure regimes constrain water use, emissions accounting, and reporting \cite{iso14046,ghgprotocol2011,eu_eed2023, eu_dc_reporting,eu_csrd}. Cybersecurity requirements constrain access, segmentation, control authority, and automation \cite{iec62443,nist80082r3,nist800207,iso27001,eu_nis2}. These requirements are not traded against technical performance; they determine which candidate actions may enter $\mathcal{F}(t)$.

Performance verification is separate from this admissibility screen. Its role is to determine whether an authorized action produced the intended result and whether a secondary effect appeared after actuation. If $\mathbf{y}^{\mathrm{pre}}$ and $\mathbf{y}^{\mathrm{post}}$ are vectors of measured indicators before and after the response, the observed change is

\begin{equation}
\label{eq:imd_observed}
\Delta\mathbf{y}^{\mathrm{obs}}
=
\mathbf{y}^{\mathrm{post}}-\mathbf{y}^{\mathrm{pre}}.
\end{equation}

Repeated comparison between expected and observed outcomes can refine facility-specific action models and reduce reliance on transferred literature evidence. Table~\ref{tab:imd_verification_revised} defines the proposed verification dimensions.

\begin{table*}[!t]
\centering
\caption{System-level verification indicators for IMD-DC. The vector of
per-domain indicators is the primary output. Any aggregate score is secondary
and is not used as a real-time control objective.}
\label{tab:imd_verification_revised}
\small
\begin{tabular}{@{}cL{0.16\textwidth}L{0.39\textwidth}L{0.26\textwidth}@{}}
\toprule
 & \hdr{Indicator} & \hdr{Basis} & \hdr{Purpose in verification} \\
\midrule

$s_{E}$ & Energy efficiency &
Facility energy relative to IT energy or another declared facility-efficiency
reference &
Checks whether the response increased facility energy overhead \\

$s_{G}$ & Grid interaction &
PCC ramp behavior, verified flexible capacity for a stated notice and
duration, and compliance with required electrical limits &
Checks whether an internal improvement produced an adverse grid response \\

$s_{W}$ & Water &
Water intensity together with the scarcity condition of the supplying basin
and the cooling mode used during the reporting period &
Prevents portfolio averages from concealing concentrated local water use \\

$s_{C}$ & Carbon &
Time-resolved operational emissions together with available embodied-emission
information for installed hardware &
Checks whether operational improvement shifts burden toward procurement or
replacement \\

$s_{R}$ & Reliability &
Committed service delivered, recovery within required time, and operation
inside declared electrical and thermal limits &
Checks whether efficiency or flexibility was obtained by reducing service
margin \\

$s_{S}$ & Cyber-physical posture &
Verified controls on communication and access paths capable of producing a
physical effect, weighted by consequence where a validated method exists &
Checks whether coordination increased reachable control authority or
introduced an unmanaged path \\

\bottomrule
\end{tabular}
\end{table*}

The six indicators may be reported individually. Where a single comparison number is also required, an optional Data-Center Resilience and Sustainability Index (DRSI) can combine normalized indicators through a weighted geometric mean with minimum floors,

\begin{equation}
\label{eq:imd_index_revised}
\mathrm{DRSI} =
\begin{cases}
\displaystyle\prod_{i} s_{i}^{\,w_{i}},
& s_{i}\geq\tau_{i}\ \ \forall i,\\[6pt]
\text{not assigned},
& \text{otherwise},
\end{cases}
\qquad
\sum_i w_i=1,\quad w_i\geq 0 .
\end{equation}

The geometric form limits compensation between dimensions, while the floors prevent a high score in one dimension from masking failure in another. Weights and floors are governance choices and must be reported with the index \cite{oecd2008composite}. The DRSI is retained only as an assessment and reporting mechanism. It is not placed inside the real-time coordination rule because the cross-domain propagation relationships and the weights are not validated physical quantities. The per-domain vector remains the primary verification output.

\subsection{Illustrative operating scenario}
\label{subsec:imd_illustration}

Consider a hyperscale AI campus in a water-constrained region entering a period in which permitted withdrawal is reduced. The monitoring layer detects the approaching water limit and requests candidate responses. The environmental module proposes increased use of dry heat rejection and water-aware workload timing; the operations module proposes a higher coolant supply temperature within equipment limits; and the grid module identifies periods in which additional cooling electricity can be served with lower system loading. A full switch to dry rejection is technically available and reduces water consumption, but the coordinator determines that the additional electrical demand would exceed the site's approved summer operating limit during peak hours. Geographic workload relocation is also technically possible but is excluded if data-residency or service requirements prohibit the destination. The remaining admissible response can therefore combine a moderate coolant temperature adjustment, partial dry rejection outside the peak period, and deferral of non-critical work. The important result is not that the trade-off disappears. The response is accepted because the water constraint is relieved without violating electrical, operational, security, or external limits. After implementation, Block~5 compares water use, facility electricity, PCC behavior, service delivery, and control-state changes before and after the response. If the measured electrical penalty is larger than expected, the facility-specific evidence associated with that action is updated for future decisions. The example therefore illustrates the intended role of IMD-DC: trade-offs are identified before actuation, bounded by other domains, and then checked against measured outcomes.

\subsection{Assumptions and limitations}
\label{subsec:imd_limits}

Four limitations bound the claims that can be made for IMD-DC. First, much of the cross-domain evidence provides direction, approximate magnitude, or mechanism rather than facility-specific response functions. That evidence is sufficient to identify which domains may be affected and to support conservative screening, but it is not sufficient to predict every secondary effect quantitatively. Operational deployment would therefore require site measurements and validated local models. Second, the framework makes decision rules explicit but does not remove judgment. The definition of an unacceptable secondary effect, the minimum maturity required for automatic execution, and the priority used when several actions remain admissible are governance and engineering choices. They should be declared before operation and changed only through controlled review. Third, empirical data describing cross-domain failure propagation remain limited. Quantitative relationships linking cooling degradation to training reliability, cyber compromise to thermal or electrical continuity, and grid disturbances to computing performance are not yet established across hyperscale AI facilities. This is why the proposed real-time layer uses admissibility screening rather than a single cross-domain numerical objective. Fourth, IMD-DC has not been implemented on a production campus. The framework organizes candidate interventions and evidence into a closed-loop decision architecture, while the illustrative scenario demonstrates the logic rather than validating performance. Field implementation should begin in advisory mode, compare recommended actions with operator decisions, and expand automatic authority only after the required measurements, interlocks, and fallback procedures have been demonstrated.

\section{Future Prospects and Discussion}

The constraints described in this review are not fixed. Several technologies now under active development could change them substantially within the service life of facilities being designed today. The clearest near-term trend is continued improvement in computing efficiency. Each accelerator generation delivers more computation per unit of energy, and advances in packaging, memory bandwidth and interconnect design are expected to extend that trajectory \cite{patterson2022carbon, 9793366}. If this progress is accompanied by falling hardware prices, the consequence for a facility is less straightforward than it first appears. Cheaper and more efficient computing reduces the energy and cost of an individual training run or inference request, but it also lowers the barrier to performing more of them. The historical record supports this concern: efficiency gains restrained data center electricity growth for much of the 2010s \cite{masanet2020recalibrating}, yet demand has since risen sharply as model scale, experimentation and deployment expanded \cite{thompson2020computational, schwartz2020greenai, wu2022sustainableai}. Lower prices would also shorten the economic life of installed equipment, shifting emissions and material flows toward manufacturing and disposal even while operational energy per computation falls \cite{gupta2021chasing, schneider2025lifecycle}. The likely result is therefore not a smaller facility but a denser one, in which the same power envelope holds more capable equipment and the binding constraint remains where it already sits, in electrical delivery and heat removal.

A related development concerns the network. Optical interconnects and improved collective communication could relax the inter-node bandwidth limit that presently caps useful cluster size \cite{9793366,9810039,wu2025alltoall}. Should this succeed, substantially larger clusters become practical, which raises campus demand further and sharpens the synchronized power transitions that the grid already finds difficult to absorb \cite{zero2020, ai_load_dynamics_2025}. The improvement is genuine, but its benefit is realized in the operational domain while its cost appears at the point of common coupling.

Developments in energy supply act on the domain where the evidence of strain is strongest. Large-scale renewable deployment, cheaper storage and firm low-carbon generation would relieve both the carbon and the capacity problem, yet neither removes the temporal mismatch between variable supply and continuous compute demand: annual clean-energy volume is not the same quantity as hourly coincident supply, and extended autonomy requires storage or firm generation at a scale that grows directly with campus size \cite{10227588, agarwal2021redesigning}. A nearer-term development is a change in how the facility behaves electrically. Grid-forming converter control would allow facility power electronics to support system stability rather than only to consume from it \cite{9939785, 9638094}, and grid-interactive operation is moving from demonstration toward routine practice \cite{TAKCI20253661, 10255103, vaidhynathan2025vulcan}. The slow variables remain slow: transmission build-out and transformer manufacture are unlikely to accelerate enough to remove interconnection delay as a limiting factor \cite{iea2025transmission, cisa2024transformer}. It is also worth noting that each of these developments converts the facility from a passive load into an active participant, which requires additional control authority and telemetry and therefore enlarges the surface that must be secured \cite{nist80082r3}.
 
Thermal and water technologies follow the same pattern. Two-phase and immersion cooling, higher permissible coolant temperatures, and improved dry heat rejection would raise the density ceiling and reduce water dependence \cite{alkez2025cooling, ashrae_tc9_2021}. The cost generally appears as additional electrical demand, higher capital expenditure, or a facility design with less in common with conventional practice. Heat reuse is the one intervention capable of converting a waste stream into useful energy, but its value depends on a year-round offtaker existing near the site, which is a siting and contractual condition rather than a technical one \cite{wahlroos2017utilizing, huang2020prosumers}. Improvements in hardware reuse, component recovery and longer service life would reduce material burden directly, although current disclosure of retirement volumes and recovery rates is too limited to establish how much of that potential is being realized \cite{forti2024global}.
 
Finally, control and security technologies will determine how much of the above can be used safely. Digital twins and automated multi-domain control offer the coordination that the four domains presently lack \cite{chen2023advance, huang2021data}, while maturing zero-trust and operational-technology security practice offers a way to manage the resulting exposure \cite{nist800207, iec62443}. The risk is that the same consolidation which enables coordination also concentrates authority and makes correct operation dependent on the integrity of the data supplied to it \cite{li2023critical, data_poisoning}. For this reason, automated authority over physical plant should remain bounded by deterministic protection and safety interlocks that sit outside the optimizing logic \cite{alshiekh2018shielding}.
 
Taken together, these developments do not resolve the coupled problem this review describes; they relocate it. Cheaper computing shifts burden from energy to materials and to absolute demand; larger clusters shift it from the fabric to the grid; low-water cooling shifts it from the watershed to the electrical system; and automation shifts it from operations to security. This is precisely the behavior the framework proposed in Section~\ref{sec:imddc} is intended to handle, because new technologies enter it as additional candidate actions whose cross-domain consequences are screened in the same way as existing ones. Moreover, for several of these developments the decisive uncertainty is not technical feasibility but measurement: whether hourly clean supply, embodied emissions, basin-level water use, and cyber-physical exposure are recorded well enough to show whether a claimed improvement produced a system-level benefit. Closing that measurement gap is likely to matter as much as any individual technology considered here.

\section{Conclusion}
This review examined hyperscale AI data centers as coupled cyber-physical infrastructure rather than as independent computing facilities. A PRISMA-based review screened 1,509 records and retained 155 sources spanning peer-reviewed studies, standards, regulatory instruments, national-laboratory reports, and technical documentation. The evidence was synthesized across four domains: operations, grid and energy interaction, environmental sustainability, and cyber-physical security. The review shows that increasing accelerator density shifts facility constraints toward electrical delivery, heat removal, reliability, and infrastructure scaling; large and programmable loads create new grid-planning and dynamic-operating concerns; water, operational carbon, embodied emissions, and hardware turnover require broader environmental accounting; and increasing IT/OT connectivity creates control paths through which cyber events can produce physical consequences. A central finding is that these challenges cannot be treated independently. An intervention that improves one domain can transfer part of its cost, resource demand, or risk to another. The proposed Integrated Multi-Domain Data Center framework (IMD-DC) addresses this coupling through common monitoring, domain-specific candidate actions, cross-domain admissibility screening, external operating constraints, and post-action verification. The framework provides a structured basis for evaluating facility decisions without assuming that a local improvement produces a system-level benefit. The reviewed future developments in computing, networking, cooling, energy supply, grid-interactive operation, and cyber-physical control may change which constraints become binding, but they do not remove the need for cross-domain coordination. Sustainable and resilient operation of hyperscale AI data centers therefore depends on measuring and managing the facility as one interconnected system across computing, electrical, thermal, environmental, and cyber-physical boundaries.
\bibliography{references}
\end{document}